\PassOptionsToPackage{sort&compress}{natbib}
\documentclass[final,5p,numbers]{elsarticle}
\usepackage{graphicx}
\usepackage{mathptmx}
\usepackage{amsmath, amssymb}
\usepackage{microtype}
\usepackage{listings}
\usepackage{multirow}
\usepackage{xcolor}
\usepackage{float}
\usepackage{caption, subcaption}
\usepackage{tabularx}
\usepackage{threeparttable}
\usepackage{tikz}
\usepackage{braket}
\usepackage{listings, verbatim}
\usepackage[colorlinks,citecolor=blue,urlcolor=blue,linkcolor=blue]{hyperref}
\usepackage{orcidlink}

\usetikzlibrary{arrows.meta, positioning, calc, fit}

\definecolor{codegreen}{rgb}{0,0.6,0}
\definecolor{codegray}{rgb}{0.5,0.5,0.5}
\definecolor{codepurple}{rgb}{0.58,0,0.82}
\definecolor{backcolour}{rgb}{0.95,0.95,0.92}

\lstdefinestyle{mystyle}{
    backgroundcolor=\color{backcolour},   
    commentstyle=\color{codegreen},
    keywordstyle=\color{magenta},
    numberstyle=\tiny\color{codegray},
    stringstyle=\color{codepurple},
    basicstyle=\ttfamily\footnotesize,
    breakatwhitespace=false,         
    breaklines=true,                 
    captionpos=b,                    
    keepspaces=true,                 
    numbers=left,                    
    numbersep=5pt,                  
    showspaces=false,                
    showstringspaces=false,
    showtabs=false,                  
    tabsize=2
}
\newcommand{\jax}{JAX}
\newcommand{\nulattice}{\texttt{NuLattice}}

\journal{Computer Physics Communications}

\begin{document}

\begin{frontmatter}

\title{High-performance computing of atomic nuclei with \nulattice{}}

\author[a]{Vivekaditya~Booshan\texorpdfstring{\,\orcidlink{0009-0004-3109-9960}}{}}
\ead{v21@ornl.gov}

\author[a,b,c]{Matthias~Heinz\texorpdfstring{\,\orcidlink{0000-0002-6363-0056}}{}\corref{author}}
\ead{matthias.heinz@riken.jp}

\author[d,b]{Thomas~Papenbrock\texorpdfstring{\,\orcidlink{0000-0001-8733-2849}}{}}
\ead{tpapenbr@utk.edu}

\cortext[author] {Corresponding author.}

\address[a]{National Center for Computational Sciences, Oak Ridge National Laboratory, Oak Ridge, Tennessee 37831, USA }
\address[b]{Physics Division, Oak Ridge National Laboratory, Oak Ridge, Tennessee 37831, USA}
\address[c]{RIKEN Nishina Center for Accelerator-Based Science, RIKEN, Wako 351-0198, Japan}
\address[d]{Department of Physics and Astronomy, University of Tennessee, Knoxville, Tennessee 37996, USA}

\begin{abstract}
We update \nulattice{}, a Python software package for ab~initio computations of atomic nuclei on lattices. The Hartree-Fock and coupled-cluster implementations are written in \jax{}, providing CPU, single-GPU, and multi-GPU capabilities. The improvements are a first step toward simulating heavier nuclei on large lattices and demonstrate the viability of sparse algorithms. We present results for a variety of light and medium-light nuclei up to neon, show scaling capabilities, and discuss current limitations and future efforts. \\

\noindent \textbf{PROGRAM SUMMARY}

\begin{small}
\noindent
{\em Program Title:}                                        \nulattice{} v2.0 \\
{\em CPC Library link to program files:} (to be added by Technical Editor) \\
{\em Developer's repository link:} \href{https://github.com/NuLattice}{\nolinkurl{github.com/NuLattice}} \\
{\em Licensing provisions:} 
BSD 3-clause \\
{\em Programming language:}                                Python   \\
{\em Nature of problem:}\\
Ab~initio computations of atomic nuclei on large lattices needed to simulate nuclear dynamics require significant computational resources. \\
{\em Solution method:}\\
Using \jax{}, a Python library for numerical computing, we accelerate and scale the sparse \nulattice{} algorithms to solve the Hartree-Fock and coupled-cluster methods. Dense and sparse tensor contractions are accelerated using GPUs. Expensive data objects are sharded, allowing them to be distributed across multiple ranks. As a result, \nulattice{} is able to use all GPUs of a high-performance computing node and scale across multiple nodes.
\end{small}
   \end{abstract}
\end{frontmatter}

\section{Introduction} \label{sec:intro}

Ab~initio computations of nuclei~\cite{hergert2020}
start from nuclear forces from effective field theory~\cite{epelbaum2009, machleidt2011}
and solve the many-body Schr\"odinger equation
using quasi-exact or systematically improvable many-body methods.
In the past two decades,
such computations have advanced tremendously.
In particular, ab~initio calculations have shifted from being explanatory
to being predictive;
they now regularly provide key predictions for, e.g., the structure of exotic isotopes~\cite{hagen2017, morris2018, Tichai:2023epe, sun2025, Bonaiti2025},
nuclear matrix elements for new physics searches~\cite{Belley:2023lec, Heinz:2024cwg, Gennari:2024sbn, Ng:2025hgx}, precision studies~\cite{koszorus2021,limuli2025,Door2025}, 
and nuclear properties and reactions for nucleosynthesis and fusion~\cite{Hupin:2018biv, Kuske:2025tsm, Li:2025exk,atkinson2025}.

Many ab~initio approaches for simulating nuclei employ continuum coordinate-space bases~\cite{carlson2015}
or alternatively harmonic oscillator bases~\cite{dickhoff2004,barrett2013, hagen2014, hergert2016, soma2020b}.
Calculations of nuclei on discrete spatial lattices offer a compelling alternative~\cite{Lee:2025req}.
For a long time such lattice computations of nuclei were primarily restricted to
auxiliary field Monte Carlo methods.
However, recent work has extended this to other nonperturbative methods~\cite{rothman2025, gu2026, Rothman2026NuLattice, Rothman:2026ixb},
including the publication of the open-source Python library \nulattice{}~\cite{Rothman2026NuLattice}.

In this paper, we present algorithmic advances in the coupled-cluster and Hartree-Fock implementations within \nulattice{}, a Python library for ab~initio computations of atomic nuclei on lattices. The initial release, \nulattice{}~v1~\cite{Rothman2026NuLattice}, presented results for light nuclei (with mass number $A \leq 16$) on small lattices (with $L < 6$ lattice sites in each direction). Hartree-Fock computations of $^{16}$O on a lattice with $L=6$ were presented in Ref.~\cite{Rothman:2026ixb}. Computations on larger lattices took impractically long times. To overcome this bottleneck, we migrated \nulattice{} to \jax{}~\cite{jax0p7p1github} to leverage native GPU acceleration and sharding, and we made improvements to its data structures and algorithms.
The resulting release, \nulattice{} v2.0~\cite{booshan_2026_25224609_release}, is described in this paper. It sets the computational foundation for future simulations of nuclear dynamics.

This paper is structured as follows: In Sec.~\ref{sec:methods}, we review the methods used in this paper, including basics of \jax{} and of lattice Hartree-Fock and coupled-cluster computations.
Sections~\ref{sec:HF} and~\ref{sec:ccsd} describe the algorithmic and data structure developments used to accelerate Hartree-Fock and coupled-cluster computations, respectively.
Finally, we discuss the limitations of these developments and the future directions for further improvement in Sec.~\ref{sec:limits}
before concluding in Sec.~\ref{sec:conclusion}.

\section{Methods} \label{sec:methods}
\subsection{Scientific computing with \jax{}} \label{sec:methods:jax}
\jax{} provides NumPy-like interfaces for numerical computing while adding compilation, automatic differentiation, vectorization, and distributed execution. This makes it particularly suitable for scientific applications like \nulattice{}, where the dominant operations are tensor contractions, linear algebra routines, and iterative numerical kernels. Much of the NumPy and SciPy programming model is preserved, allowing existing numerical algorithms to be expressed in familiar Python syntax while targeting CPUs and accelerators.

A distinguishing feature of \jax{} is its functional programming model. Standard \texttt{jax.Array} objects are immutable: rather than modifying an array in place, an operation returns a new array value. This restriction gives the compiler a clearer description of data dependencies and avoids ambiguities caused by aliasing or mutation. Although naively this appears to require additional copies, the compiled operations do not necessarily need to reproduce the functional semantics; the XLA (Accelerated Linear Algebra) compiler may reuse buffers, fuse operations, or eliminate intermediate arrays when their values are no longer required.

The functional programming model is closely coupled to \jax{}'s just-in-time (JIT) compilation of functions. When a JIT-compiled function is invoked, \jax{} traces its array operations into an intermediate representation (\textit{jaxpr}), lowers the computation to StableHLO~\cite{stableHLO}, and compiles for the target hardware. The resulting executable is cached and reused for subsequent calls with compatible shapes, data types, and static arguments. Consequently, while Python is used to describe the numerical calculation, the repeated execution in fact occurs inside compiled kernels.

We illustrate these concepts with an example in Listings~\ref{lst:babylonianNumPy} and~\ref{lst:babylonianJAX},
where we show the Babylonian method for square
roots, $x \leftarrow (x + a/x)/2$, applied to all elements of an array $a$ at
once, implemented with NumPy and with \jax{}. 

\suppressfloats[t]
\begin{figure}[t]
\begin{lstlisting}[language=Python, label={lst:babylonianNumPy},
  caption={Square roots of all elements of an array with the Babylonian method,
  implemented with NumPy.}]
import numpy as np

def babylonian_sqrt(a):
    x = np.ones_like(a, dtype=float)
    for _ in range(10):
        x += a / x
        x *= 0.5
    return x
\end{lstlisting}

\begin{lstlisting}[language=Python, label={lst:babylonianJAX},
  caption={Square roots of all elements of an array with the Babylonian method,
  implemented with \jax{}.}]
import jax
import jax.numpy as jnp

@jax.jit
def babylonian_sqrt(a):
    x = jnp.ones_like(a)
    for _ in range(10):
        x = 0.5 * (x + a / x)
    return x
\end{lstlisting}
\end{figure}

In NumPy, we update \texttt{x} in
place, which reduces the number of temporary arrays created in each iteration.
In \jax{}, arrays cannot be modified in place, so we write the update as an
expression. Taken literally, every iteration then creates three new arrays, for
$a/x$, $x + a/x$, and the final result, and this is indeed what happens when
the function is executed eagerly, i.e., without \texttt{jax.jit}.

With \texttt{jax.jit}, the compiler sees all ten iterations at once, and none
of these arrays is stored. XLA fuses the 30 array operations into a single
vectorized loop over the elements of $a$: each element is read once, updated
ten times in registers, and written once. The NumPy version, in contrast,
passes over the full array three times per iteration.

PyTorch~\cite{pytorch} follows a different approach: by default, it executes
each operation as soon as Python reaches it. Written in PyTorch, the loop in
Listing~\ref{lst:babylonianJAX} would therefore store all three new arrays in
every iteration, just like the eager \jax{} version. Compilation is available
through \texttt{torch.compile}, but as an additional layer: it compiles the
parts of a function that it can capture and runs the rest in Python. For code
that it cannot capture, e.g., a branch that depends on the values in an array,
it splits the function into separately compiled pieces (so-called graph
breaks), and obtaining a single compiled function can require restructuring
the code. In \jax{}, the functional programming model and the tracing described
above lead to pure functions with fixed array shapes from the start, which
\texttt{jax.jit} compiles as a single unit. We explored both PyTorch and \jax{}
for \nulattice{}. For the largely static tensor algebra in \nulattice{}, \jax{}
provided a more direct path from NumPy-style code to compiled kernels and, in
practice, yielded better performance than the corresponding PyTorch
implementation.

\jax{}'s array abstraction extends naturally to distributed-memory execution. Devices are first organized into a virtual mesh.
For example, eight GPUs can be arranged in a $4\times2$ mesh with axes named \texttt{x} and \texttt{y},
which can be declared in \jax{} as follows:
\begin{lstlisting}[language=Python]
import jax

mesh = jax.make_mesh((4, 2), ("x", "y"))
\end{lstlisting}
Then the axes of large tensors are mapped onto that mesh through sharding specifications.
\begin{lstlisting}[language=Python]
from jax.sharding import NamedSharding
from jax.sharding import PartitionSpec as P

spec = P("x", "y", None, None)  # for p, q, r, s
a = jax.device_put(a, NamedSharding(mesh, spec))
\end{lstlisting}
We ``shard'' the tensor into eight parts, each stored on a different device.
The axis \texttt{p} is split four ways,
and the axis \texttt{q} is split two ways, while \texttt{r} and \texttt{s} are not split.
A distributed \texttt{jax.Array}, like array \texttt{a} above, is programmed as a single global array, while its data remain partitioned across accelerators and, potentially, multiple hosts. 
The compiler partitions each operation according to these shardings and inserts the required collective communication.
For example, the contraction
\texttt{jnp.einsum("pqrs,qt->ptrs", a, m)} with a matrix \texttt{m[q,t]} is
written exactly as for a single device. Since \texttt{q} is split along the
mesh axis \texttt{y}, each device computes a partial sum, and the compiler adds
the all-reduce over \texttt{y} that combines them. A contraction over
\texttt{r} and \texttt{s}, which are not split, requires no communication.

As a result, we can use the same numerical routines for local and distributed
execution, changing primarily the array placement and sharding specifications
rather than maintaining separate distributed implementations. The choice of
sharding still determines how much data must be communicated, so it remains a
key design decision. PyTorch offers similar abstractions with
\texttt{DeviceMesh} and \texttt{DTensor}, but unless the code
is compiled, the sharding of each operation and the communication it requires
are determined one operation at a time at run time. In \jax{}, the compiler
partitions the complete function at once and can therefore plan the
communication across operations.

\subsection{Lattice basis and Hamiltonians} \label{sec:methods:hamiltonians}

We compute nuclei starting from nucleons (protons and neutrons) and nuclear Hamiltonians.
We employ a lattice basis consisting of the single-particle states
\begin{equation}
    \ket{p} = \ket{(x, y, z), t_z, s_z}.
\end{equation}
The spatial coordinates $x$, $y$, and $z$ are discretized with lattice spacing $a$
such that
\begin{equation} x \in \{0, a, 2a, \ldots, (L - 1)a\} \end{equation}
with the lattice extent $L$ and periodic boundary conditions, i.e., $x = aL = 0$ and similarly for the $y$ and $z$ directions.
Each lattice site $(x, y, z)$ can accommodate four nucleons
(two isospin projections $t_z$ times two spin projections $s_z$).
The total dimension of the single-particle basis is then 
\begin{equation}
\label{nstat}
 N_s=4L^3   
\end{equation}
with a simulation volume of $V=(aL)^3$.
Reaching larger $L$ allows one to either increase the simulation volume or decrease the lattice spacing to achieve a finer resolution.

The creation operator $a^\dagger_p$ creates a nucleon in the state $\ket{p}$ and the annihilation operator $a_p$ removes it:
\begin{align}
    a^\dagger_p \ket{0} &= \ket{p}, \\
    a_p \ket{p} &= \ket{0},
\end{align}
with the physical vacuum $\ket{0}$.

Nuclear Hamiltonians consist of the kinetic energy $T$ and two- and three-nucleon potentials $V_\mathrm{NN}$ and $V_\mathrm{3N}$, respectively.
The full Hamiltonian can then be written in the form
\begin{align}
    H &= \sum_{pq} T^p_{q}\, a^\dagger_p a_q + \frac{1}{4}\sum_{pqrs} V^{pq}_{rs}\, a^\dagger_p a^\dagger_q a_s a_r  \nonumber \\
    &\quad + \frac{1}{36} \sum_{pqrstu}W^{pqr}_{stu}\, a^\dagger_p a^\dagger_q a^\dagger_r a_u a_t a_s\,,
\end{align}
with the one-, two-, and three-body matrix elements $T^{p}_{q}$, $V^{pq}_{rs}$, and $W^{pqr}_{stu}$.
Because nuclear forces are finite-ranged, the tensors $V^{pq}_{rs}$ and $W^{pqr}_{stu}$ are very sparse when using a spatial lattice basis~\cite{gu2026, Rothman2026NuLattice}.
\nulattice{} uses this sparsity to perform nontrivial computations of nuclei even on laptops.
The updates to the Hartree-Fock and coupled-cluster parts of the code described below continue to use this sparsity on GPUs and in distributed contexts.

In this work, unless otherwise stated, we use a Hamiltonian from leading-order pionless effective field theory~\cite{bedaque2002}. The specific Hamiltonian we use is from Ref.~\cite{Rothman2026NuLattice}, 
and the dimensionless two- and three-body couplings $v=-8.0$ and $w=5.5$
were adjusted for a lattice spacing $a=2.0$~fm to the ground-state energies of $^2\mathrm{H}$ and $^{4}\mathrm{He}$.
The interactions have zero range, making this Hamiltonian very sparse~\cite{gu2026}. 
However, leading-order pionless effective field theory is realistic only for few-nucleon systems~\cite{platter2005,kirscher2010,lensky2016,konig2016};
it does not bind alpha particles into nuclei once cutoffs become sufficiently large (or interactions become sufficiently short ranged)~\cite{contessi2017,bansal2018,bazak2019}.
In this work, 
we primarily focus on the simple Hamiltonian from Ref.~\cite{Rothman2026NuLattice} to analyze performance improvements from moving to \jax{} and to directly compare to previous results.
More realistic Hamiltonians include subleading finite-range corrections and pion exchange.
As one example of this, we also explore computations using the Hamiltonian from Ref.~\cite{elhatisari2017},
which consists of a smeared two-body contact and one-pion exchange.

The implementations of these Hamiltonians were not optimized in this update to \nulattice{}.
The construction and optimization of more sophisticated and accurate lattice Hamiltonians
is left for future developments.

\subsection{Hartree-Fock method} \label{sec:methods:hartree_fock}

Hartree-Fock (HF) solves for the lowest-energy Slater determinant of a system,
$\ket{\Phi_\mathrm{HF}}$, with a density matrix $\rho^\mathrm{HF}$.
This state is a mean-field approximation to the ground state of the system.
It is often qualitatively correct in some respects
but ultimately lacks beyond-mean-field correlations
crucial for a quantitative description of nuclear structure and dynamics.  

The Hartree-Fock equations are solved iteratively starting from an initial density matrix $\rho^{p}_{q}$ characterizing the starting state $\ket{\Phi}$.
The density matrix is the matrix of one-body matrix elements of the one-body density operator
\begin{equation}
    \rho^{(1)} = \sum_{pq} \rho^{p}_{q} a^\dagger_p a_q
\end{equation}
with the matrix elements
\begin{equation}
    \rho^{p}_{q} = \braket{\Phi | a^\dagger_q a_p | \Phi}\,.
\end{equation}
In each iteration, one first constructs the Hartree-Fock Hamiltonian, also known as the Fock matrix $F$, with elements
\begin{equation}
    F^{p}_{q} = T^p_{q} + \sum_{rs} V^{pr}_{qs} \rho^{s}_{r} + \frac{1}{2}\sum_{rstu} W^{prs}_{qtu} \rho^{t}_{r} \rho^{u}_{s}\,.
    \label{eq:HFHamiltonian}
\end{equation}
Diagonalization of the Fock matrix yields a set of eigenvalues $\varepsilon_p$ (in ascending order) and the unitary transformation matrix $C$,
where the columns are the corresponding eigenvectors.
The eigenvectors are the expansion coefficients for an updated basis where the basis states have the single-particle energies $\varepsilon_p$.
Taking the $A$ states with the lowest single-particle energies to be occupied allows one to construct a new density matrix,
\begin{equation}
\label{rho_HF}
    \rho^\mathrm{new} = C_\mathrm{occ} C_\mathrm{occ}^\dagger \ ,  
\end{equation}
where $C_\mathrm{occ}$ is the $N_s\times A$ dimensional submatrix of $C$ that consists of the $A$ eigenvectors corresponding to the occupied states. 
In practice, one often uses the mixture
$\rho = \alpha\rho^\mathrm{new} + (1-\alpha)\rho^\mathrm{old}$
of the new and old (i.e., from the previous iteration) density matrices
with a mixing parameter $0<\alpha\leq 1$. 
This density matrix then starts  a new iteration.
The iterative process stops once a termination criterion has been reached;
in \nulattice{} we terminate once the sum of residuals $\sum \left|\rho^\mathrm{new} - \rho^\mathrm{old}\right|$ falls below a threshold $\varepsilon$.\footnote{
Note that $\rho^\mathrm{new}$ is the unmixed density matrix of Eq.~\eqref{rho_HF},
so this criterion does not depend on $\alpha$.
}

The computational cost of Hartree-Fock calculations is dominated by two operations:
\begin{enumerate}
    \item the contraction of the density matrix with the two- and three-body matrix elements when constructing the Fock matrix in Eq.~\eqref{eq:HFHamiltonian};
    \item the diagonalization of the Fock matrix.
\end{enumerate}
For a sparse Hamiltonian, contraction of the density matrix with the two- and three-body matrix elements
is implemented via a simple loop over all of the nonzero matrix elements~\cite{Rothman2026NuLattice}.
For example, the following contraction,
\begin{equation}
    F^p_{r} \leftarrow \sum_{qs} V^{pq}_{rs} \rho^{s}_{q}\,,
    \label{eq:FockMatrixContraction}
\end{equation}
may be evaluated as follows:
\begin{lstlisting}[language=Python, caption={Example contraction of two-body matrix elements with the density matrix, as implemented in \nulattice{} v1.}, label=listingHFContraction]
import numpy as np
def contract_v2_with_density(v2, density):
    result = np.zeros_like(density)
    for (p, q, r, s, val) in v2:
        result[p, r] += val * density[s, q]
        result[q, r] -= val * density[s, p]
        result[p, s] -= val * density[r, q]
        result[q, s] += val * density[r, p]
    return result
    
\end{lstlisting}
Note that in \nulattice{} we only store matrix elements $V^{pq}_{rs}$ with $p < q$ and $r < s$.
This means that to recover the full unrestricted expression in Eq.~\eqref{eq:FockMatrixContraction} we need to include all four antisymmetric combinations by hand.
A similar implementation is possible for the contribution of the three-body matrix elements, with 36 terms in total.
The cost of this function clearly scales with the number of nonzero two-body matrix elements. 
For short-ranged Hamiltonians and very large bases, this cost is of order $\mathcal{O}(N_s)$, though the prefactor might be large; for the long-ranged but local Coulomb interaction it is of order $\mathcal{O}(N_s^2)$. These costs are generally subleading compared to the cost of a full diagonalization of an $N_s\times N_s$ matrix, which is $\mathcal{O}(N_s^3)$.

This means that the dominant cost is typically the diagonalization of the dense Fock matrix.
Its storage cost is $\mathcal{O}(N_s^2)$ and its full diagonalization cost is $\mathcal{O}(N_s^3)$.
The diagonalization of the Fock matrix can be easily achieved using standard linear algebra solvers, for example, the NumPy function \texttt{eigh}, but these become rather expensive for large basis sizes.
However, Eq.~\eqref{rho_HF} shows that one does not need a full diagonalization of the Fock matrix; one only needs its lowest $A$ eigenvectors with $A\ll N_s$ on large lattices. We exploit this detail in this update of \nulattice{}. 

\subsection{Coupled-cluster method} \label{sec:methods:coupled_cluster}

The coupled-cluster method~\cite{kuemmel1978,bishop1991,bartlett2007,hagen2014} solves for the ground state of the system
starting from a reference state $\ket{\Phi}$.
This reference state defines the hole  states,
which are occupied in $\ket{\Phi}$ and labeled by the indices $i, j, k, \dots$,
and the particle states,
which are unoccupied in $\ket{\Phi}$ and labeled by the indices $a, b, c, \dots$. In what follows, we adhere to this notation and use $p,q,r,\dots$ for general single-particle states.  
The reference state also defines the normal-ordered Hamiltonian
\begin{align}
    H &= E_\mathrm{ref} + \sum_{pq} F^p_{q}\, \{a^\dagger_p a_q\}
    + \frac{1}{4} \sum_{pqrs} \Gamma^{pq}_{rs}\, \{a^\dagger_p a^\dagger_q a_s a_r\} \nonumber \\
    &\quad + \frac{1}{36} \sum_{pqrstu} W^{pqr}_{stu}\, \{a^\dagger_p a^\dagger_q a^\dagger_r a_u a_t a_s \}\,,
    \label{eq:NOHamiltonian}
\end{align}
where the brackets $\{\cdot\}$ indicate the normal ordering with respect to the reference state. 
Normal ordering accounts for the nontrivial vacuum, i.e., the reference state $\ket{\Phi}$.
The normal-ordered interactions in Eq.~\eqref{eq:NOHamiltonian}
generate the remaining particle-hole excitations of the reference state
required to compute the ground state.
We refer to Ref.~\cite{Rothman2026NuLattice} for explicit expressions for the reference state energy $E_\mathrm{ref}$
and the normal-ordered one- and two-body matrix elements $F^{p}_{q}$ and $\Gamma^{pq}_{rs}$.

From the reference state and the normal-ordered matrix elements,
the coupled-cluster method solves for the ground state using an exponential ansatz:
\begin{equation}
    \ket{\Psi} = e^{T}\ket{\Phi}.
\end{equation}
The unknowns that must be solved for are the matrix elements of the cluster operator $T$,
which efficiently parametrizes particle-hole excitations of the reference state.
In the coupled-cluster with singles and doubles (CCSD) approximation,
$T$ is truncated at the level
\begin{align}
    T &= T_1 + T_2 = \sum_{ai} t^a_{i}\, a^\dagger_a a_i + \frac{1}{4}\sum_{abij}\, t^{ab}_{ij}a^\dagger_a a^\dagger_b a_j a_i\,.
\end{align}
These are solved for iteratively by computing the similarity-transformed Hamiltonian
\begin{equation}
    \overline{H} = e^{-(T_1+T_2)}H e^{T_1 + T_2}
    \label{eq:CCSDHbar}
\end{equation}
and updating the cluster amplitudes such that the conditions 
\begin{align}
\label{ccsd}
\overline{H}^a_{i} &\equiv \braket{\Phi | a^\dagger_i a_a\, \overline{H} | \Phi} = 0\,, \nonumber \\
\overline{H}^{ab}_{ij} &\equiv \braket{\Phi | a^\dagger_i a^\dagger_j a_b a_a\, \overline{H} | \Phi} = 0\,
\end{align}
are fulfilled. This implies that the similarity-transformed Hamiltonian~\eqref{eq:CCSDHbar} generates no one-particle--one-hole and no two-particle--two-hole excitations when acting on the reference state. In \nulattice{}, the iteration stops when the relative change of the correlation energy is below $\varepsilon$ and the largest change of an amplitude $t^a_i$ or $t^{ab}_{ij}$ is below $\varepsilon_t$; all our calculations use $\varepsilon=\varepsilon_t=10^{-8}$.\footnote{As for Hartree-Fock, the amplitude change refers to the update before it is mixed with the previous amplitudes. We use the mixing parameter 0.5 in all our calculations.}

Computing $\overline{H}$ in Eq.~\eqref{eq:CCSDHbar} amounts to evaluating the CCSD diagrams~\cite{shavittbartlett2009},
which are  large-scale tensor contractions between the cluster amplitudes $t^a_i$, $t^{ab}_{ij}$
and the normal-ordered matrix elements $F^{p}_{q}$, $\Gamma^{pq}_{rs}$, and $W^{pqr}_{stu}$.
In \nulattice{},
CCSD is the most sophisticated approximation implemented so far,
although more precise truncations~\cite{kucharski1998,bartlett1990,taube2008} are well established in nuclear physics~\cite{hagen2014}.
Moreover, we employ the normal-ordered two-body approximation for the Hamiltonian,
neglecting the contribution of the residual three-body matrix elements $W^{pqr}_{stu}$.
This is a controlled approximation~\cite{hagen2007a,roth2012,hebeler2023} 
and becomes an exact simplification in the CCSD approximation when using zero-range interactions~\cite{rothman2025}.

Computationally, the main challenges in CCSD are
\begin{enumerate}
    \item the evaluation of expensive tensor contractions;
    \item the storage of the rank-4 tensors $t^{ab}_{ij}$, $\Gamma^{pq}_{rs}$.
\end{enumerate}
In \nulattice{}, the most prohibitive storage costs
would come from the blocks of $\Gamma^{pq}_{rs}$ with three or four particle indices,
as the number of particle states ($N_p = N_s-A$) is far greater than the number of hole states ($A$).
Storing $\Gamma^{ab}_{cd}$ and $\Gamma^{ab}_{ci}$ in a sparse format as discussed above solves this challenge,
leaving the tensors $t^{ab}_{ij}$, $\Gamma^{ab}_{ij}$,
$\Gamma^{ai}_{bj}$, each with two hole and two particle indices, as the primary storage bottleneck.
These are currently stored as dense arrays in \nulattice{},
which becomes a limiting factor when scaling to larger lattices. In particular, the accelerated solution of the coupled-cluster equations via direct inversion in the iterative subspace (DIIS)~\cite{scuseria1986} requires storing $t^{ab}_{ij}$ from several successive iterations. In this release of \nulattice{}, we distribute these tensors as sharded objects. 

In our computations, the CCSD tensor contractions are evaluated in two ways
depending on which blocks of the Hamiltonian contribute,
either via dense contractions or via sparse contractions.
An example of a dense tensor contraction is
\begin{equation}
    \overline{H}^{ab}_{ij} \leftarrow \frac{1}{4} \sum_{cdkl} \Gamma^{kl}_{cd} t^{cd}_{ij} t^{ab}_{kl}\,.
\end{equation}
In \nulattice{} v1~\cite{Rothman2026NuLattice}, such dense tensor contractions were evaluated using the \texttt{einsum} method,
specifically the \texttt{opt\_einsum} library~\cite{Smith2018},
which automatically factorizes contractions involving multiple tensors,
yielding an efficient and readable implementation.

On the other hand, the tensor contraction
\begin{equation}
    \overline{H}^{ab}_{ij} \leftarrow \frac{1}{2} \sum_{cd} \Gamma^{ab}_{cd} t^{cd}_{ij} 
\end{equation}
involves a sparse block of $H$. 
Using the sparse storage scheme, this can be implemented via a simple loop:
\begin{lstlisting}[language=Python, 
caption=Example of a sparse tensor contraction in CCSD as implemented in \nulattice{} v1., 
label=listingSparseContractCCSD]
import numpy as np
def evaluate_abcd_cdij_to_abij(v_pppp, t2):
    result = np.zeros_like(t2)
    for (a, b, c, d, v) in v_pppp:
        result[a,b,:,:] += (
            0.5 * v * t2[c,d,:,:]
        )
    return result
\end{lstlisting}
Here, \texttt{v\_pppp} contains all four antisymmetric permutations of each stored matrix element, so the loop runs over unrestricted indices and keeps the factor $1/2$.

\section{Accelerating Hartree-Fock}
\label{sec:HF}

Hartree-Fock has been significantly improved with respect to \nulattice{} v1 (see Fig.~\ref{fig:hf:complexity}).
In addition to the migration to \jax{}, 
this performance improvement is due to three main changes:
\begin{enumerate}
\item the use of improved data structures for sparse matrix elements;
\item JIT compilation of computationally intensive methods;
\item a new Davidson eigensolver to solve for the lowest eigenstates of the Fock matrix.
\end{enumerate}
In this section, we detail each of these improvements
and illustrate their impact on the performance of Hartree-Fock computations.

\subsection{Improved data structures for sparse matrix elements} \label{sec:hf:data_structures}
In previous versions, \nulattice{} represented one-, two-, and three-body matrix elements as nested Python lists,
\begin{lstlisting}[language=Python]
op1 = [[p, q, val], ...]
op2 = [[p, q, r, s, val], ...]
op3 = [[p, q, r, s, t, u, val], ...]
\end{lstlisting}
where \texttt{p}, \texttt{q}, \dots~are single-particle indices and \texttt{val} is the corresponding matrix element.
This corresponds to an ``array-of-structures'' storage scheme.
In this update, this representation is replaced by separate arrays for indices and values:
\begin{lstlisting}[language=Python]
class Operator:
    indices: Array[N, K]
    values: Array[N]
\end{lstlisting}
Here, \texttt{N} is the number of nonzero matrix elements and \texttt{K} is the rank of the sparse tensor (two times the rank of the operator),
setting the number of indices associated with each element.

The resulting ``structure-of-arrays'' representation stores homogeneous data in dense \jax{} arrays rather than collections of Python objects. 
This improves memory locality and, more importantly, permits functions that loop over and manipulate matrix elements to be expressed directly as vectorized array operations.
As a result, the new representation eliminates Python-level loops in favor of vectorized contractions while remaining easily readable.
For example, the code in Listing~\ref{listingHFContraction} is replaced with
\begin{lstlisting}[language=Python, caption={Example contraction of two-body matrix elements with the density matrix, including JIT compilation, as implemented in this paper.}, label=listingHFContractionJAX]
import jax
import jax.numpy as jnp

@jax.jit
def contract_v2_with_density_jax(
    indices, values, density
):
    p, q, r, s = indices.T
    val = values
    
    res = jnp.zeros_like(density)
    res = res.at[p, r].add(+val * density[s, q])
    res = res.at[q, r].add(-val * density[s, p])
    res = res.at[p, s].add(-val * density[r, q])
    res = res.at[q, s].add(+val * density[r, p])
    return res
\end{lstlisting}

These vectorized contractions are also JIT-compatible,
allowing larger computational kernels to be compiled into a single fused operation, eliminating intermediate memory allocations and minimizing global bandwidth bottlenecks.

\subsection{JIT compilation}
Performance-critical methods in the Hartree-Fock solver are compiled using \texttt{jax.jit}. 
On the first invocation, \jax{} traces the sequence of array operations and allows the resulting computation to be compiled by the XLA compiler, which produces an optimized executable for the target hardware. 
Subsequent calls with compatible input shapes and types reuse the compiled executable, amortizing the initial compilation cost.

This is particularly advantageous for our use case where the same methods are called repeatedly during HF iterations. Compilation removes Python overhead from these repeated operations and permits optimizations across the complete computational kernel, including operation fusion and elimination of intermediate arrays. In this respect, the structure-of-arrays representation and JIT compilation are complementary: the former exposes the calculation as array operations, while the latter optimizes their repeated execution.

\subsection{The Davidson eigensolver}

For large lattices, obtaining the eigenvectors of the Fock matrix
is the dominant bottleneck for the Hartree-Fock solver
(for both time and memory). However, we do not actually need to diagonalize the full Fock matrix; we only need its lowest $A$ eigenvectors, see Eq.~\eqref{rho_HF}.
The Davidson eigensolver~\cite{DavidsonMethod} addresses this opportunity. 
It is a subspace-projection method that efficiently computes
the lowest eigenvalues and eigenvectors of the Fock matrix.

The Davidson method solves the eigenvalue problem in a trial subspace that is significantly smaller than the full basis. We found that the computation in a subspace of dimension $2A$ is sufficient to converge the lowest $A$ eigenvalues.
Given an orthonormal basis $V \in \mathbb{C}^{N_s \times 2A}$, projecting the standard eigenvalue problem
\begin{equation}
FX=X\Theta
\end{equation}
onto this subspace gives
\begin{equation}
(V^{\dagger}FV)Y=Y\Theta,
\end{equation}
where $X=VY$ contains the Ritz vectors and $\Theta$ their corresponding Ritz values. 
Following the projection, only the small matrix $V^{\dagger}FV \in \mathbb{C}^{2A \times 2A}$ must be diagonalized.

The residual matrix
\begin{equation}
R = FX - X\Theta
\end{equation}
measures how closely the Ritz vectors satisfy the full eigenvalue problem. 
If the residuals are nonzero, they point in complementary directions to $X$
and can be used to extend the subspace used in the projection by the Davidson algorithm.
Standard Davidson methods apply a preconditioning step to the residual matrix $R$.
We found that this step leaves the time per iteration unchanged, but in some cases it increases the number of Hartree-Fock iterations by up to a factor of three. 
The preconditioning only very rarely reduces the number of iterations.
This has also been found in other contexts~\cite{Stathopoulos1995}.
\nulattice{} therefore extends the subspace with the residuals themselves.

The matrices $X$ and $R$ together can be used to determine a new trial basis $V_\mathrm{new}\in \mathbb{C}^{N_s \times 2A}$ for the next iteration,
using a QR decomposition to obtain an orthonormal basis for the space spanned by $X$ and $R$ together.
This is what is done in standard Davidson solvers,
allowing the trial basis to grow with each iteration.
In \nulattice{}, only $A$ eigenvectors are required and $A\ll N_s$.
Therefore, we keep the size of the trial basis $V$ fixed
and update it after each iteration with the lowest $A$ Ritz vectors in $X$
and the corresponding residuals $R$.
Specifically, the new trial basis is
\begin{equation}
V^{(k+1)} = \operatorname{orth}\left(
\left[X^{(k)},R^{(k)}\right]
\right),
\end{equation}
where $k$ labels the Davidson iteration and $X^{(k)}$ and $R^{(k)}$ each contain $A$ columns, representing the best $A$ eigenvectors and the new search directions outside the current span given by the residuals, respectively.
As a result, the trial basis maintains a fixed width of $2A$ throughout the calculation.

This fixed-width formulation is particularly suitable for \jax{}. Every Davidson iteration operates on arrays of identical shape, allowing the complete iteration loop to be JIT-compiled without dynamically changing the search-space dimension. Furthermore, the $A$ Ritz vectors and correction vectors are processed as blocks, replacing independent matrix-vector products with matrix-matrix operations that are more efficiently executed on accelerators and distributed devices. The implementation performs a fixed number of Davidson refinement steps and is initialized using the occupied orbitals from the preceding Hartree-Fock iteration.
Relative to a full eigendecomposition, the auxiliary eigensolver storage is reduced from $\mathcal{O}(N_s^2)$ to $\mathcal{O}(A N_s)$, since the Davidson trial basis contains only $2A$ vectors.

By default, \nulattice{} performs a final full eigendecomposition of the converged Fock matrix, which can be computationally expensive. If the complete  basis of Hartree-Fock orbitals is not needed, this full diagonalization may be disabled. 

\begin{figure}[t!]
\centering
\includegraphics{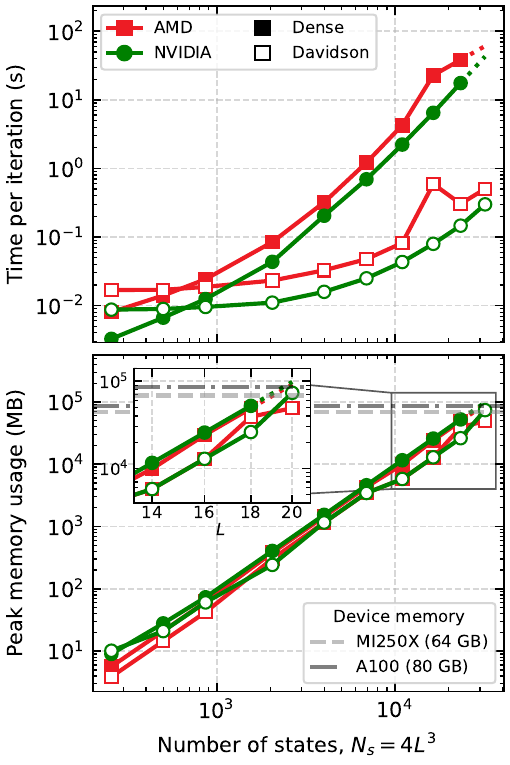}
\caption{Time per Hartree-Fock iteration (top) and peak memory usage (bottom) for Hartree-Fock calculations of $^{16}\mathrm{O}$ on one NVIDIA A100 80~GB (green circles) and one graphics compute die (GCD) of an AMD MI250X (red squares) for lattices with the single-particle basis dimension $N_s=4L^3$. 
We compare calculations using the dense eigensolver (solid symbols) and the Davidson eigensolver (open symbols).
In the bottom panel, the dashed lines indicate the theoretical maximum VRAM for each GPU. 
Dotted lines are extrapolations for basis sizes where the dense calculation could not be completed.
The JIT compilation time is excluded. 
Times are medians over nine timed runs; for $L \geq 10$, the 25th--75th percentile range lies within 0.5\,\% of the median.
The ranges are smaller than the symbols and thus not shown.
Peak memory is recorded once per calculation; independent repetitions agree exactly.
Runs were performed on Frontier and Perlmutter.}
\label{fig:hf:davidson}
\end{figure}

\subsubsection{Performance of the Davidson eigensolver}

\begin{figure}[t!]
    \centering
    \includegraphics{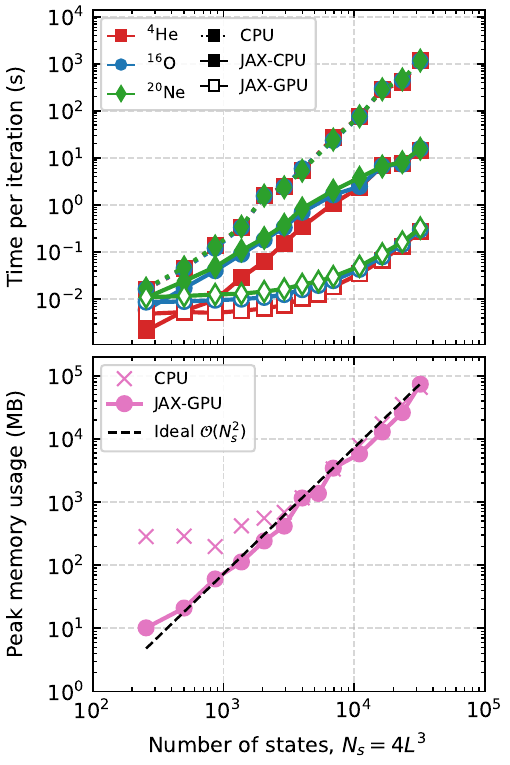}
    \caption{
        Time per iteration (top) and peak memory usage (bottom) of Hartree-Fock computations of selected nuclei
        for lattices with extents $L \in \{4, \ldots, 12, 14, 16, 18, 20\}$ on Perlmutter.
        In the top panel, we compare the time per iteration of \nulattice{} v1 (``CPU,'' with dotted lines),
        \nulattice{} v2 running with \jax{} on the CPU (``JAX-CPU,'' with solid lines and solid symbols),
        and \nulattice{} v2 running with \jax{} on the GPU (``JAX-GPU,'' with solid lines and open symbols)
        for calculations of $^{4}\mathrm{He}$ (red squares), $^{16}\mathrm{O}$ (blue circles), and $^{20}\mathrm{Ne}$ (green diamonds).
        The JIT compilation time is excluded.
        Times are medians over nine timed runs; for $L \geq 10$, the 25th--75th percentile range lies within 0.4\,\% of the
        median for JAX-GPU, within 5\,\% for JAX-CPU, and within 12\,\% for \nulattice{} v1.
        The ranges are smaller than the symbols in all cases and thus not shown.
        Peak memory is recorded once per calculation; independent repetitions agree exactly on the GPU and within
        0.9\,\% for \nulattice{} v1.
        In the bottom panel, we compare the peak memory usage of \nulattice{} v1 (``CPU,'' crosses)
        and \nulattice{} v2 running with \jax{} on the GPU (``JAX-GPU,'' circles) of $^{16}$O.
        The black dashed line indicates the expected $\mathcal{O}(N_s^2)$ scaling. 
        The memory usage of \nulattice{} v2 running with \jax{} on the CPU is omitted.
        GPU runs used one NVIDIA A100 80~GB. CPU runs used one Perlmutter CPU node (2$\times$ AMD EPYC 7763).
    }
    \label{fig:hf:complexity}
\end{figure}

Figure~\ref{fig:hf:davidson} compares dense diagonalization with the Davidson eigensolver on NVIDIA A100 80~GB and AMD MI250X accelerators. Reported execution times exclude JIT compilation.\footnote{
Throughout this work, unless stated otherwise in the captions, we perform timing measurements on nine runs with a fixed
number of iterations (20 for Hartree-Fock and 14 for CCSD) after an initial warm-up run, all started from the same
initial conditions; \nulattice{} v1, which involves no compilation, is timed without a warm-up run.
The timings therefore exclude JIT compilation and one-time device-memory
allocation. For the iterative Hartree-Fock and CCSD
solvers, we mostly report the time per iteration, defined as the median over the nine runs of the median time per
iteration of each run, excluding its first iteration; the figure and table captions state the 25th--75th percentile range over the nine runs.
Energies and iteration counts come from one additional run to convergence.
The runtimes in Table~\ref{tab:perlmutter} are the time per iteration multiplied by this number of iterations, which
can vary slightly with the lattice size, e.g., between 97 and 111 Hartree-Fock iterations.
Peak memory is recorded once per calculation, over all of its runs. On GPUs, it is the largest device memory in
use reported by the \jax{} allocator. On CPUs, it is the increase of the resident set size of the process during the
solves (Figs.~\ref{fig:hf:complexity} and~\ref{fig:hf:pure_sparsity}) or the maximum resident set size of the
process (Fig.~\ref{fig:ccsd:cpu_gpu}).
Comparisons with \nulattice{} v1 in this paper use its latest release, v1.3~\cite{rothman_2026_25179127}.
All details are given in the reproduction package accompanying this paper~\cite{booshan_2026_25221416_repr}.}
The comparison is intended to assess the two eigensolvers on each architecture rather than to benchmark the accelerators against one another.

Both methods reproduce the same Hartree-Fock solution to numerical precision. Across all calculations, the dense and Davidson energies agree to all recorded digits, i.e., to $10^{-8}$~MeV or about $10^{-10}$ relative to the energy.

The principal advantage of Davidson is the reduction in eigensolver working memory. Although total peak memory remains approximately quadratic in $N_s$ because the dense Fock matrix is retained, Davidson substantially reduces the prefactor by avoiding a full eigendecomposition and storing only the required low-lying eigenspace. As a result, $L=20$ calculations fit on both accelerators, with peak memory usages of 49~GB (MI250X) and 74~GB (A100), whereas the dense diagonalization could not be completed at $L=20$ on either accelerator.

Davidson also becomes increasingly advantageous in execution time as the model space grows. Dense diagonalization incurs the cost of computing the complete spectrum, while Davidson computes only the occupied states required by Hartree-Fock. At the largest lattice sizes for which both methods can be compared, this produces speedups exceeding two orders of magnitude. The ratio of the Davidson timings on the two accelerators is also nearly constant: it lies between 1.7 and 2.1 for all lattice sizes except $L=16$, where the MI250X shows a slowdown for both eigensolvers.

Overall, the Davidson solver shifts the eigensolver from a dominant time and memory bottleneck to a substantially smaller component of the Hartree-Fock calculation while preserving the converged solution.

\subsection{Performance}

We demonstrate the performance of Hartree-Fock calculations in Fig.~\ref{fig:hf:complexity},
comparing the original Hartree-Fock implementation in \nulattice{} v1
with the updated implementation running on the CPU and GPU (denoted CPU, JAX-CPU, and JAX-GPU, respectively).
Calculations up to $L=20$ are shown for $^{4}\mathrm{He}$, $^{16}\mathrm{O}$, and $^{20}\mathrm{Ne}$.
Across the measured range, the \jax{} implementation substantially reduces execution time on both CPU and GPU, demonstrating that the improvement is not solely due to accelerator hardware. The GPU implementation provides the largest reduction and keeps calculations on the largest lattices within seconds.
We note that the Hamiltonian from Ref.~\cite{Rothman2026NuLattice} is exceptionally sparse,
and we expect the cost of Hartree-Fock computations
to increase proportionally to the number of nonzero matrix elements.

For example, the $^{20}\mathrm{Ne}$ calculation at $L=20$ ($N_s=32{,}000$) completes a Hartree-Fock solve in approximately $7.5$~s on the GPU (23 iterations of 0.32~s each), with a peak memory usage of approximately $74$~GB. More generally, GPU execution times vary only weakly with lattice size for the smaller calculations before increasing more rapidly at large $L$. This indicates a preasymptotic regime in which fixed overheads, kernel launches, synchronization, and incomplete device utilization remain comparable to the arithmetic cost. As the lattice grows, the numerical kernels become increasingly dominant and the benefit of accelerator parallelism becomes more apparent.

The empirical trends from Fig.~\ref{fig:hf:complexity} are summarized in Table~\ref{tab:hf:complexity}. They should not be interpreted as asymptotic complexities. The dominant dense operation in the iterative eigensolver is the application of the $N_s\times N_s$ Fock matrix to an $N_s\times\mathcal{O}(A)$ trial space, giving an expected $\mathcal{O}(A N_s^2)$ cost for fixed particle number $A$. By comparison, full dense diagonalization scales as $\mathcal{O}(N_s^3)$. The GPU runtime exponent of 1.61 over the present range is therefore preasymptotic: between neighboring lattice sizes, it increases from 1.2 at $L=12$--14 to 2.3 at $L=18$--20. For the exceptionally sparse Hamiltonian of Ref.~\cite{Rothman2026NuLattice}, operations proportional to the number of nonzero interaction elements remain competitive with the quadratic Davidson projection; the latter is expected to dominate at sufficiently large $N_s$.

Peak memory approaches the expected quadratic dependence at larger lattice sizes because the implementation retains dense Fock and related matrices. The optimization therefore reduces the memory prefactor rather than changing its asymptotic scaling. Less sparse Hamiltonians are expected to increase the cost of the interaction-dependent kernels and may shift the crossover to quadratic eigensolver-dominated behavior.

\begin{table}[t!]
\centering
\caption{Empirical scaling of the $^{16}\mathrm{O}$ Hartree-Fock benchmarks of Fig.~\ref{fig:hf:complexity} with the number of single-particle states $N_s$, from least-squares fits over the lattice sizes $L \geq 12$. Times are the medians of nine timed runs; fitting the 25th or 75th percentiles instead changes the exponents by at most 0.1. Exponents characterize only the measured regime and should not be interpreted as asymptotic complexities; the JAX-GPU runtime exponent still increases with $L$ at $L = 20$.}
\renewcommand{\arraystretch}{1.2}
\label{tab:hf:complexity}
\begin{tabular}{lcc}
\hline\noalign{\smallskip}
Implementation & Runtime & Peak memory \\
\noalign{\smallskip}\hline\noalign{\smallskip}
CPU & $N_s^{2.51}$ & $N_s^{1.95}$ \\
JAX-CPU & $N_s^{1.46}$ & -- \\
JAX-GPU & $N_s^{1.61}$ & $N_s^{1.97}$ \\
\noalign{\smallskip}\hline
\end{tabular}
\end{table}

\subsection{Pure sparsity} \label{sec:hf:sparsity}

\begin{figure}[t!]
    \centering
    \includegraphics{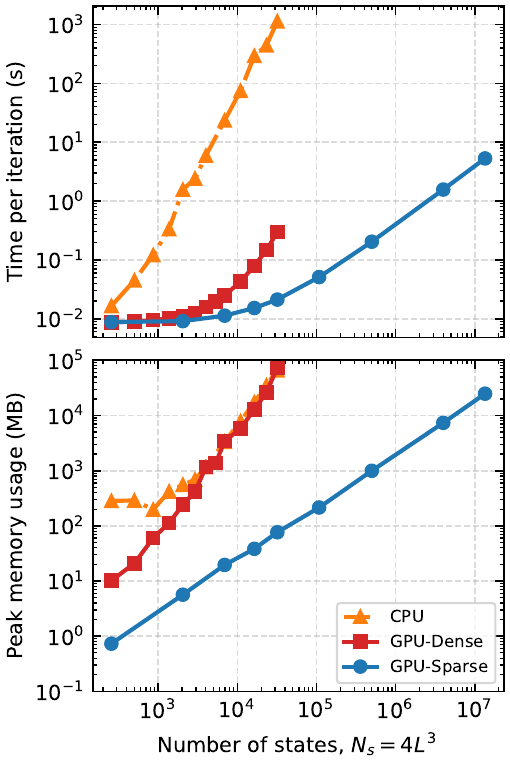}
    \caption{\label{fig:hf:pure_sparsity}
        Time per Hartree-Fock iteration (top) and peak memory usage (bottom) for $^{16}$O. Results compare \nulattice{} v1 on CPU (dashed triangles), the production dense \jax{} implementation on GPU (squares), and an experimental fully sparse \jax{} prototype (circles). JIT compilation time is excluded. Times are medians over nine timed runs; for $L \geq 10$, the 25th--75th percentile range lies within 0.4\,\% of the median for both GPU implementations and within 12\,\% for \nulattice{} v1. The ranges are smaller than the symbols in all cases and thus not shown. Peak memory is recorded once per calculation; independent repetitions agree exactly on the GPU and within 0.9\,\% for \nulattice{} v1. The sparse prototype substantially reduces memory use and extends the reachable lattice size to $L=150$. GPU runs used one NVIDIA A100 80~GB. CPU runs used one Perlmutter CPU node (2$\times$ AMD EPYC 7763).
    }
\end{figure}

To estimate the ultimate memory benefits available from exploiting lattice sparsity, we also developed an experimental fully sparse Hartree-Fock prototype. This implementation is not part of the production \nulattice{} workflow and was used only to explore the largest model spaces that could be reached without explicitly materializing dense Fock and density matrices. It only works because of the high sparsity of the Hamiltonian of Ref.~\cite{Rothman2026NuLattice}.

The prototype stores the nonzero one-, two-, and three-body interaction elements together with only the density elements required by those interactions. The occupied orbital block remains dense but contains only $A$ columns, so its storage scales as $\mathcal{O}(AN_s)$ rather than $\mathcal{O}(N_s^2)$. The sparse Fock matrix and Hartree-Fock energy are then evaluated directly from indexed gather and scatter operations over the sparse interaction structure.

This approach substantially reduces memory requirements and, for the exceptionally sparse Hamiltonian of Ref.~\cite{Rothman2026NuLattice}, also the time per iteration. Figure~\ref{fig:hf:pure_sparsity} shows this for $^{16}$O. At $L=4$, both GPU implementations are equally fast, and at $L=20$, the sparse prototype is 14 times faster per iteration (0.021~s compared to 0.30~s) while using about three orders of magnitude less memory (77~MB compared to 74~GB). The reduced storage permits calculations at lattice sizes that are inaccessible to either the dense GPU or legacy CPU implementations, reaching $L=150$ ($N_s = 13.5\times10^6$) with approximately $24.8$~GB of peak memory.

\subsection{More complex Hamiltonian}
\label{sec:hf:complex_hamiltonian}

We also performed Hartree-Fock computations based on the two-body Hamiltonian of Ref.~\cite{elhatisari2017}. 
This Hamiltonian consists of one-pion exchange and a two-body contact that exhibits local and nonlocal smearing. 
The number of nonzero matrix elements of the smeared contact is about $6\times 10^4 N_s$ asymptotically, which is four orders of magnitude larger than for the zero-range interaction we considered so far. While this Hamiltonian does not yield realistic ground-state energies~\cite{Rothman:2026ixb}, it provides us with another opportunity to examine the performance of the present implementation of \nulattice{}.

Table~\ref{tab:perlmutter} shows the energies, execution times (excluding JIT compilation), and memory usage for Hartree-Fock computations of $^{16}$O on lattices with extent $L$ using a single 40~GB A100 GPU node on Perlmutter (see~\ref{sec:appendix:hardware_specs} for hardware specifications). The GPU is faster than the CPU by a factor that increases from 8 at $L=4$ to 19--25 for $L=7$--10. The GPU memory does not limit these calculations: at $L=10$, the peak memory usage is 24.6~GB. We finally note that, even using a single CPU and no GPU acceleration, the new version of \nulattice{} using \jax{} is about two orders of magnitude faster than the previous version~\cite{Rothman2026NuLattice}. 

\begin{table}[t!]
    \renewcommand{\arraystretch}{1.2}
    \centering
    \caption{
        Hartree-Fock computations of $^{16}$O using the Hamiltonian of Ref.~\cite{elhatisari2017} on lattices with extent $L$. We report the energies ($E_\mathrm{HF}$, in MeV), \jax{} CPU and GPU runtimes ($T_\mathrm{JAX\text{-}CPU}$, $T_\mathrm{JAX\text{-}GPU}$, in seconds), number of iterations, and the peak GPU memory usage (in GB). Runtimes are the median time per iteration over nine timed runs multiplied by the number of iterations; the 25th--75th percentile ranges lie within 4\,\% (CPU) and 0.3\,\% (GPU) of the medians. Computations were performed on a 40~GB Perlmutter GPU node: GPU runs used one NVIDIA A100 40~GB, and CPU runs used the node's AMD EPYC 7763.
    }
    \label{tab:perlmutter}
    \begin{tabular}{crrrrr}
        \hline\noalign{\smallskip}
        $L$ & $E_\mathrm{HF}$ & $T_\mathrm{JAX\text{-}CPU}$ & $T_\mathrm{JAX\text{-}GPU}$ & Iter. & Mem. \\ 
        \noalign{\smallskip}\hline\noalign{\smallskip}
        4 & $-218.618$ & 18.2 & 2.2 & 111 & 0.9 \\
        5 & $-214.137$ & 48.9 & 3.2 & 98 & 2.4 \\
        6 & $-213.371$ & 74.6 & 4.4 & 97 & 4.4 \\
        7 & $-213.141$ & 122.8 & 6.3 & 97 & 7.2 \\
        8 & $-213.112$ & 222.1 & 9.7 & 97 & 11.3 \\
        9 & $-213.089$ & 322.4 & 12.9 & 97 & 17.0 \\
        10 & $-213.097$ & 410.3 & 17.8 & 97 & 24.6 \\
        \noalign{\smallskip}\hline
    \end{tabular}
\end{table}

\section{Accelerating CCSD} 
\label{sec:ccsd}

CCSD has also been significantly improved with respect to \nulattice{} v1 (see Fig.~\ref{fig:ccsd:cpu_gpu}).
In addition to the migration to \jax{}, 
this performance improvement is due to four main changes:
\begin{enumerate}
\item the use of the same improved data structures for sparse matrix elements used in Hartree-Fock computations (see Sec.~\ref{sec:hf:data_structures});
\item improvements to the implementation of DIIS;
\item JIT compilation of CCSD tensor contractions;
\item distributed computations using multiple nodes and multiple GPUs via topology-aware sharding in \jax{}.
\end{enumerate}
In this section, we detail each of these improvements
and illustrate their impact on the performance of CCSD computations.

\subsection{Improvements to DIIS} \label{sec:ccsd:diis}
    Direct inversion in the iterative subspace accelerates the solution of the nonlinear CCSD amplitude equations by combining several previous iterates~\cite{scuseria1986}. Defining the amplitude vector as $\mathbf{T}^{(i)}=(T_1^{(i)},T_2^{(i)})$, the extrapolated amplitudes are
    \begin{equation}
    \mathbf{T}_{\mathrm{DIIS}}
    =
    \sum_{i=2}^{m} c_i \mathbf{T}^{(i)},
    \qquad
    \sum_{i=2}^{m}c_i=1.
    \end{equation}
    In this implementation, the error vector is approximated by the change between consecutive iterates,
    \begin{equation} \label{eqn:diis_error}
    \mathbf{e}^{(i)}
    =
    \left(\Delta T_1^{(i)},\Delta T_2^{(i)}\right),
    \qquad
    \Delta T_n^{(i)}=T_n^{(i)}-T_n^{(i-1)}.
    \end{equation}
    The Pulay matrix is therefore
    \begin{equation} \label{eqn:diis}
    B_{ij}
    =
    \left\langle \Delta T_1^{(i)},\Delta T_1^{(j)}\right\rangle_{\mathrm{F}}
    +
    \left\langle \Delta T_2^{(i)},\Delta T_2^{(j)}\right\rangle_{\mathrm{F}},
    \end{equation}
    where $\langle\cdot,\cdot\rangle_{\mathrm{F}}$ denotes the Frobenius inner product. The oldest error vector $\mathbf{e}^{(1)}$ is not used, and after each extrapolation, the history restarts from $\mathbf{T}_{\mathrm{DIIS}}$, so DIIS is applied every $m$ iterations, as in \nulattice{} v1.

    The amplitude history is maintained using Python \texttt{deque}s of maximum length $m+1$. Rather than retaining a second history containing the error tensors in Eq.~\eqref{eqn:diis_error}, these tensors are reconstructed from adjacent amplitude entries when Eq.~\eqref{eqn:diis} is evaluated. The method therefore stores $m+1$ amplitude pairs rather than approximately $2m+1$ amplitude-sized objects, nearly halving the memory associated with DIIS. All CCSD calculations in this work use $m=4$, i.e., five stored amplitude pairs.

    Only the history bookkeeping is left outside the JIT-compiled CCSD kernel; the stored \jax{} arrays remain device-resident. Python \texttt{deque} mutation is incompatible with \jax{}'s statically shaped functional state and would require fixed-size buffers with explicit indexing and masking. This additional complexity provides limited benefit because the Pulay system is small and DIIS is applied only after the history has been populated.
    
\subsection{JIT compilation of tensor contractions} \label{sec:ccsd:jit}
    The original implementation evaluated each CCSD diagram independently using \texttt{opt\_einsum}~\cite{Smith2018} with a NumPy backend. Although \texttt{opt\_einsum} optimizes the contraction order, each diagram is dispatched from Python and intermediate results are materialized between calls. In the \jax{} implementation, dense contractions were switched to \texttt{jnp.einsum}, while sparse interaction blocks were implemented using indexed gather and scatter-add operations.
     
    \begin{figure}[t!]
        \centering
        \includegraphics{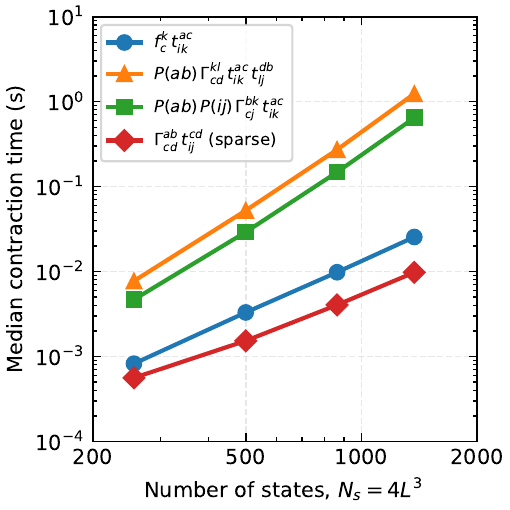}
        \caption{Execution time of representative CCSD contractions for $^{16}\mathrm{O}$ on lattices of extent $L \in \{4, \ldots, 7\}$ with number of single-particle states $N_s=4L^3$. Timings exclude the initial JIT compilation; each point is the median of nine runs, each of which is itself the median of 20 evaluations. The 25th--75th percentile range over the nine runs, which lies within 1\,\% of the median, is smaller than the symbols and thus not shown. Dense contractions are evaluated using \texttt{jnp.einsum}, while the sparse contraction uses indexed gather and scatter-add operations. Calculations were performed on one MI250X GCD of Frontier.}
        \label{fig:ccsd:compare_diagrams}
    \end{figure}

    As mentioned in Sec.~\ref{sec:methods:jax}, through each iteration, the size and type of each contraction are fixed. This is a prime candidate for JIT compilation, and so diagrams involving $T_1$ and $T_2$ were grouped into respective diagram functions. Compiling the complete $T_2$ update as a single function, however, produced large compiler graphs and increased the number of simultaneously live intermediates. Because these intermediates have the same high-rank structure as $T_2$, their overlapping lifetimes substantially increased peak device memory. The update was therefore divided into smaller compiled groups, discussed in Sec.~\ref{sec:ccsd:scaling:chunking_diagrams}. This limits intermediate lifetimes at the cost of fewer opportunities for fusion across diagrams.

    To characterize the cost of different contraction patterns after JIT compilation, four CCSD kernels were selected for benchmarking. These span both dense contractions and the indexed operations required for sparse interaction tensors. The selected kernels are
    \begin{align*}
    t^{a}_{i} &\leftarrow \sum_{ck} f_{c}^{k}\,t^{ac}_{ik}, \\
    t^{ab}_{ij} &\leftarrow -P(ab)\, P(ij) \sum_{ck} \Gamma^{bk}_{cj}\,t^{ac}_{ik}, \\
    t^{ab}_{ij} &\leftarrow P(ab) \sum_{cdkl}  \Gamma_{cd}^{kl}\,t^{ac}_{ik}\,t^{db}_{lj} ,\\
    t^{ab}_{ij} &\leftarrow \frac{1}{2} \sum_{cd} \Gamma^{ab}_{cd}\,t^{cd}_{ij}.
    \end{align*}
    In these expressions $P(ab) = 1 - P_{ab}$,
    where the permutation operator $P_{ab}$ exchanges indices $a$ and $b$ in the subsequent expression.
    For example, $P(ab)\, t^{ab}_{ij} = t^{ab}_{ij} - t^{ba}_{ij}$.

    The first provides a simple two-operand dense contraction contributing to the $T_1$ update. The second produces a $T_2$ contribution and additionally applies the $P(ab)P(ij)$ antisymmetrization operators. The third represents a nonlinear contribution containing two $T_2$ amplitudes and tests optimization of a multi-operand dense contraction. Finally, the $\Gamma^{ab}_{cd}t^{cd}_{ij}$ contribution tests the sparse particle-particle interaction representation.

    Figure~\ref{fig:ccsd:compare_diagrams} shows the steady-state execution time of these kernels after JIT compilation. The different kernels exhibit substantially different costs despite operating on the same CCSD amplitudes, illustrating why a single implementation strategy is not optimal for all diagrams. Dense contractions benefit directly from XLA optimization of the complete contraction and permutation operations, whereas the sparse $\Gamma^{ab}_{cd}$ term avoids materializing the otherwise prohibitively large $N_p^4$ interaction tensor. We have $N_p\approx N_s$, and the time for the dense contractions $f^k_c t^{ac}_{ik}$, $P(ab)\Gamma^{kl}_{cd}t^{ac}_{ik}t^{db}_{lj}$, and $P(ab)P(ij)\Gamma_{cj}^{bk}t_{ik}^{ac}$ scales indeed as $N_s^2$, $N_s^3$, and $N_s^3$, respectively. The sparse contraction itself scales approximately as $N_s$, but the result is inserted into an array whose size scales as $N_s^2$.  

    The memory requirements of these contractions also differ substantially. For the $L=7$ calculation, the $T_2$ amplitudes alone occupy approximately $3.8$~GB in double precision. Dense contractions requiring an additional tensor with the same $N_p^2A^2$ structure therefore require approximately $7.5$~GB of input storage before accounting for temporary intermediates. In contrast, the sparse $\Gamma^{ab}_{cd}$ representation adds only a negligible amount of storage beyond $T_2$ itself.

\subsection{Single-device performance}
\begin{figure}[t!]
        \centering
        \includegraphics{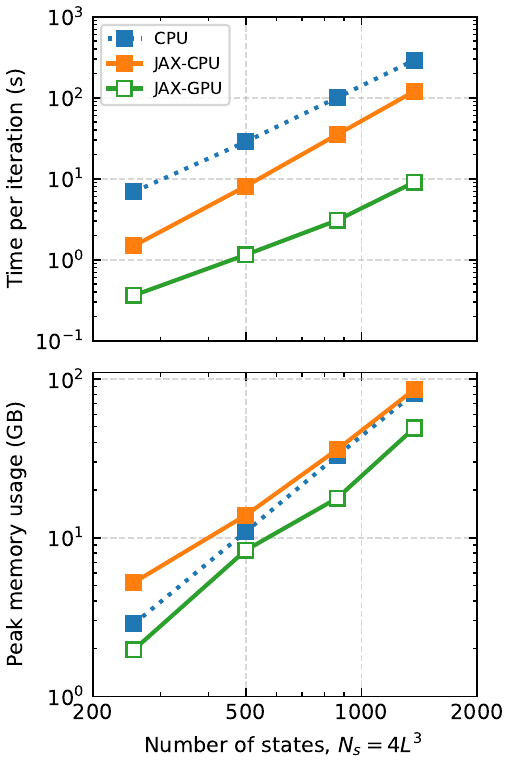}
        \caption{
        Time per iteration (top) and peak memory usage (bottom) of CCSD computations of $^{16}$O for lattices with extents $L\in \{4, 5, 6, 7\}$.
        We compare calculations using \nulattice{} v1 (``CPU,'' blue with dotted lines),
        \nulattice{} v2 running with \jax{} on the CPU (``JAX-CPU,'' orange with solid lines and solid symbols),
        and \nulattice{} v2 running with \jax{} on the GPU (``JAX-GPU,'' green with solid lines and open symbols).
        JIT compilation time is excluded. 
        Times are medians over nine timed runs; the 25th--75th percentile range, which lies within 1.2\,\% of the median,
        is smaller than the symbols and thus not shown.
        Peak memory is recorded once per calculation; independent repetitions agree within 0.2\,\%.
        Runs were performed on Frontier. GPU runs used one MI250X GCD. CPU runs used one Frontier node (AMD EPYC 7A53,
        56 of its 64 cores).
        }
        \label{fig:ccsd:cpu_gpu}
    \end{figure}

    Figure~\ref{fig:ccsd:cpu_gpu} compares the original implementation with the \jax{} implementation executed on a single CPU or GPU for $^{16}$O. Across $L \in \{4, \ldots, 7\}$, \jax{} reduces the CPU time per iteration by factors of 2.4--4.6, while GPU execution provides per-iteration speedup factors of 19--33 relative to the original implementation. 

\subsection{Scaling CCSD to multiple nodes} \label{sec:ccsd:scaling}
The dominant CCSD arrays, including $t_{ij}^{ab}$ and $\Gamma^{ab}_{ij}$, grow quadratically with the basis size (specifically like $N_p^2 A^2$). Distributing these arrays across accelerators reduces the local memory requirement and permits calculations beyond the capacity of a single device. Two implementation details were required to make this distribution practical: (i) a permutation-compatible virtual device mesh and (ii) smaller compilation units for the $T_2$ diagrams.
    
\subsubsection{Topology-aware virtual sharding} \label{sec:ccsd:scaling:topology}
\begin{figure}[t!]
    \centering
    \includegraphics{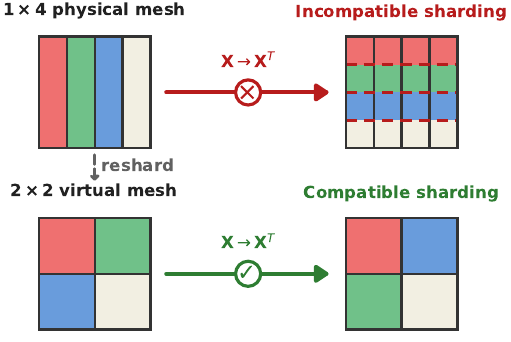}
    \caption{
        Schematic showing the mapping of a physical device allocation onto the two-dimensional virtual mesh used to shard the particle indices of the CCSD tensors. 
        For four devices, the physical $1\times4$, $2\times2$, and $4\times1$ arrangements are represented by the same virtual $2\times2$ mesh. Exchanging the particle indices consequently exchanges chunks of equal size.
    }
    \label{fig:ccsd:mesh}
\end{figure}

Computing $\overline{H}^{ab}_{ij}$ in Eq.~\eqref{ccsd} requires exchanging the particle indices through permutations $P(ab)$ and $P(ab)P(ij)$ to properly antisymmetrize the result. Thus one needs to think about how to best shard (i.e., distribute) the tensor $t_{ij}^{ab}$ over a number of \texttt{nodes} and \texttt{gpus}.  Let us introduce a mesh whose axes are \texttt{nodes} and \texttt{gpus}.  We shard the particle indices,
meaning we distribute the array such that each process only holds a subarray with a given subset of the particle indices.
Thus we consider the amplitudes $t_{ij}^{ab}$ held in the rank-4 array \texttt{T2[a,b,:,:]} as a matrix with particle indices $a$ and $b$.  Suppose we directly assign the first two tensor dimensions to the \texttt{nodes} and \texttt{gpus} mesh axes,
splitting $a$ into $n_\mathrm{nodes}$ parts
and $b$ into $n_\mathrm{gpus}$ parts.
This would cause inefficient redistribution when $n_\mathrm{nodes}$ is different from $n_\mathrm{gpus}$. For example, on a $1\times4$ mesh, the particle dimension corresponding to the index $a$ would be unsharded while the other corresponding to the index $b$ would be divided four ways. Exchanging the particle indices, as required by the $P(ab)$ antisymmetrizer, would then change the effective partitioning of the tensor (refer to the ``incompatible'' top path in Fig.~\ref{fig:ccsd:mesh}).

The \texttt{ShardingManager} in \nulattice{} v2 resolves this problem by constructing a virtual \jax{} mesh with shape $\left(n_\mathrm{nodes},n_\mathrm{gpus}\right)$ and selecting the array partitioning (either implicitly or explicitly) according to the requested rank. The virtual mesh need not match the physical layout: our drivers construct a $q\times q$ \texttt{ShardingManager} from the total number of devices $q^2$, so a physical $1\times4$, $2\times2$, or $4\times1$ allocation becomes a $2\times2$ virtual mesh. On such a mesh, the \texttt{ShardingManager} partitions the two leading tensor dimensions over the two mesh axes,
\begin{equation*}
\texttt{PartitionSpec("nodes","gpus", None, ...)}
\end{equation*}
Consequently, a $1\times4$ or $4\times1$ run is not sharded along only one axis. Figure~\ref{fig:ccsd:mesh} shows the benefit of this virtual mesh. If the \texttt{ShardingManager} itself is constructed with a single-axis mesh, such as $1\times4$, or if \texttt{sm.prepare} is called with \texttt{rank=1}, the mesh axes are combined into a single composite axis,
\begin{equation*}
\texttt{PartitionSpec(("nodes","gpus"), None, ...)}
\end{equation*}
The leading tensor dimension is then distributed over all devices as one virtual axis. Thus, the effective partitioning depends on both the physical mesh shape and the rank requested by the sharding manager.
The downside is that an efficient sharding requires one to use a square mesh, i.e., a number of devices that is a perfect square.

\subsubsection{Performance comparison of single-device and distributed CCSD computations}

\begin{figure}[t!]
    \centering
    \includegraphics{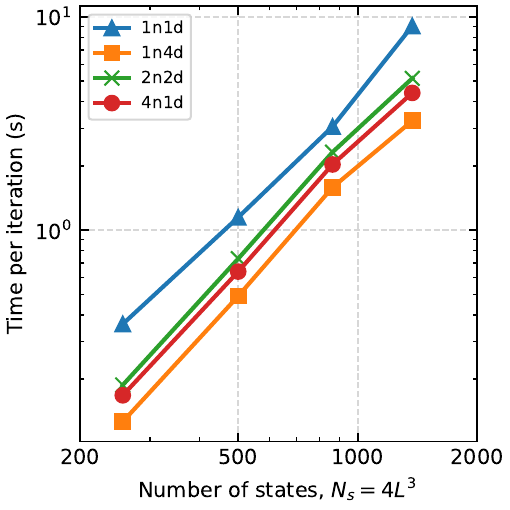}
    \caption{
        CCSD time per iteration for $^{16}\mathrm{O}$ on a single GPU (\texttt{1n1d}) and on four GPUs distributed in different ways: we consider four GPUs on a single node (\texttt{1n4d}), two nodes with two GPUs each (\texttt{2n2d}), or four nodes with one GPU each (\texttt{4n1d}). All four-GPU configurations use the same $2\times2$ virtual mesh. All of them are faster than the single GPU at every $L$; the single-node configuration (\texttt{1n4d}) is the fastest, by factors of 1.9--2.9 over \texttt{1n1d}.
        JIT compilation time is excluded.
        Times are medians over nine timed runs; the 25th--75th percentile range, which lies within 0.2\,\% of the median,
        is smaller than the symbols and thus not shown.
        Runs were performed on Frontier; each GPU is one MI250X GCD.
    }
    \label{fig:ccsd:single_vs_many_nodes}
\end{figure}

Figure~\ref{fig:ccsd:single_vs_many_nodes} shows that sharding over four GPUs reduces the time per iteration at every lattice size considered. With four GPUs on one node, the speedup over a single GPU is 1.9--2.9; at $L=7$, the time per iteration decreases from $9.06$ to $3.26$~s. Distributing the same four GPUs across two or four nodes is slower than using a single node, but still faster than a single GPU, by factors of 1.3--2.2. Multi-node sharding is therefore primarily beneficial when the calculation is too large for one node or when its computational cost is greater than the cost of communication.

\subsubsection{Chunking diagrams} \label{sec:ccsd:scaling:chunking_diagrams}
The permutation-compatible topology resolved the initial sharding problem, but further scaling was limited by the monolithic $T_2$ update. Compiling all diagrams together produced a large high-level-optimizer graph in which several full-rank contractions, transposed arrays, and communication buffers simultaneously remained live. This caused significant amounts of memory to be allocated on the GPU even when the final amplitudes were distributed.

The outer \texttt{t2Iter} routine was therefore not JIT compiled and instead changed to orchestrate a sequence of smaller JIT-compiled kernels. The fifteen dense diagrams are divided into three groups, \texttt{t2\_H2\_dense\_part1}, \texttt{t2\_H2\_dense\_part2}, and \texttt{t2\_H2\_dense\_part3}, which each evaluate five diagrams.

The sparse interaction sectors are compiled separately. The five $\Gamma^{pp}_{ph}$ diagrams are evaluated by \texttt{t2\_H2\_ppph} while the two $\Gamma^{pp}_{pp}$ ladder terms are evaluated by \texttt{t2\_H2\_pppp}. Both are evaluated using sparse indexed updates. The effective particle- and hole-space intermediates are constructed by \texttt{t2\_X}, and \texttt{t2\_final\_step} applies their contributions and the Jacobi denominator.

Within each kernel, multi-operand contractions were decomposed into binary contractions with intermediates. Intermediates with $pphh$ or $phph$ index structure are explicitly constrained to the corresponding sharding layout. This provides additional ``hints'' (via \texttt{with\_sharding\_constraint}) to the XLA backend on how to handle each diagram at the cost of live intermediates, though this is mitigated by having smaller kernels. Antisymmetrization is applied immediately through \texttt{add\_AB}, \texttt{add\_IJ}, and \texttt{add\_AB\_IJ}; the combined permutation is evaluated as two successive differences to avoid retaining all four transposed forms simultaneously.

Each kernel receives and returns the partially accumulated residual $\overline{H}_{ij}^{ab}$. Consequently, its temporary arrays can be released before the next diagram group is evaluated. The additional compilation boundaries reduce fusion across groups but substantially lower peak memory and permit the calculation to scale beyond four devices.

\begin{figure}[t!]
    \centering
    \includegraphics{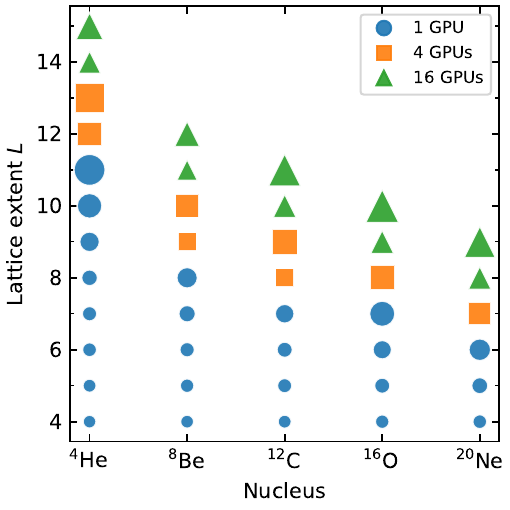}
    \caption{\label{fig:ccsd:pareto}
        Minimum tested GPU configurations required to complete CCSD calculations on Frontier as a function of nucleus and lattice extent $L$. Symbols, colors, and shapes identify the required device configuration while marker size represents the wall time of one complete CCSD solve. The allowed device counts follow from the square virtual mesh required by the sharding scheme described in Sec.~\ref{sec:ccsd:scaling:topology}. All calculations use lattice spacing $a=2$~fm and the corresponding coupling constants of Ref.~\cite{Rothman2026NuLattice}. Each GPU is one MI250X GCD.
    }
\end{figure}

Figure~\ref{fig:ccsd:pareto} summarizes the resulting computational feasibility on Frontier. For each nucleus and lattice extent $L$, the plotted configuration corresponds to the minimum tested number of GPUs on which the CCSD calculation could be completed, while marker size indicates the wall time of one complete CCSD solve. The required device counts are perfect squares because the permutation-compatible sharding (see Sec.~\ref{sec:ccsd:scaling:topology}) uses a square $q\times q$ virtual device mesh. This topology ensures that particle and hole index permutations can be represented without changing the effective partitioning.

The boundary in Fig.~\ref{fig:ccsd:pareto} should therefore be interpreted as a resource-feasibility frontier rather than a weak-scaling curve. Increasing $L$ increases the number of single-particle states, see Eq.~\eqref{nstat}, and increases both the size of the CCSD amplitudes and the cost of the dominant contractions. The minimum device count is selected primarily to make these tensors and their intermediates distributable within available device memory; it does not keep the computational work per device constant. Runtime therefore continues to increase along the frontier even as additional devices are introduced.

The precise frontier is hardware and Hamiltonian dependent. Different accelerator memory capacities, communication topologies, and interaction sparsities can shift the minimum viable configuration. To simplify deployment, \nulattice{} includes a \texttt{requirements.py} utility that enumerates device counts compatible with the required square mesh and tensor dimensions, reducing trial-and-error when selecting a distributed configuration.

\begin{figure}[t!]
    \centering
    \includegraphics{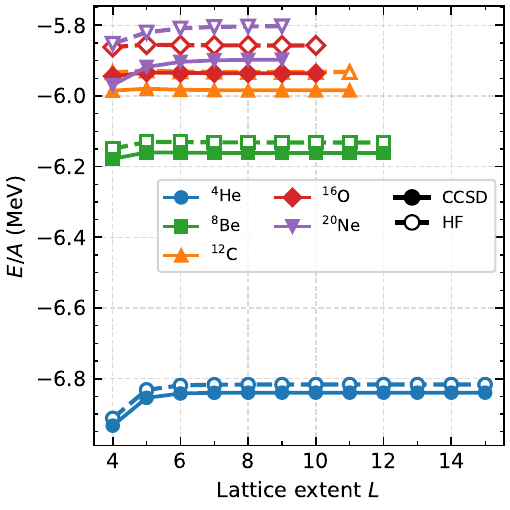}
    \caption{
        Ground-state energy per nucleon, $E/A$, obtained from Hartree-Fock (open) and CCSD (solid) calculations as a function of lattice extent $L$ for the selected nuclei. Calculations use the Hamiltonian of Ref.~\cite{Rothman2026NuLattice} with lattice spacing $a=2$~fm. The correlation energy, i.e., the energy beyond Hartree-Fock, is small, as evidenced by the small difference between the Hartree-Fock and CCSD energies. Runs were performed on Frontier.
    }
    \label{fig:ccsd:EA}
\end{figure}

Beyond computational feasibility, the distributed implementation preserves the expected physical behavior. Figure~\ref{fig:ccsd:EA} compares Hartree-Fock and CCSD ground-state energies per nucleon for calculations using the Hamiltonian of Ref.~\cite{Rothman2026NuLattice}. Open markers denote the Hartree-Fock energies and solid markers the corresponding CCSD energies. 
While our CCSD calculations do not start from a Hartree-Fock state, 
the difference between the two results is indicative of the correlation contribution introduced by CCSD.
For the lattice Hamiltonian considered here, this correlation energy remains comparatively small over the calculated model spaces, particularly relative to analogous calculations performed in a harmonic oscillator basis. Similar behavior has also been observed with more complex lattice Hamiltonians~\cite{Rothman:2026ixb}.

\section{Current limitations and future directions}
\label{sec:limits}

Using \jax{} and making algorithmic improvements allowed us to port \nulattice{} to high-performance computers. Runtimes of Hartree-Fock and coupled-cluster computations of atomic nuclei have been reduced by one to three orders of magnitude. The sharding of $T_2$ amplitudes across several devices has significantly increased the lattice sizes on which computations can be performed. 

The following limitations remain in the present implementation. First, the distributed CCSD implementation currently requires the total accelerator count to be a perfect square so that particle-index transpositions can be mapped efficiently onto a square virtual device mesh. This is an implementation constraint rather than a fundamental requirement of the coupled-cluster method.

Second, distributed scaling is additionally limited by residual collective communication. Although the largest tensors and contraction intermediates are explicitly sharded, some operations, primarily the einsum contractions, still introduce implicit gather or resharding collectives, preventing ideal weak scaling. Eliminating these remaining global communications is therefore a primary target for future optimization, although doing so may require increasingly explicit control over contraction order and communication patterns at the cost of readability.

Third, a full copy of the sparse interaction blocks $\Gamma^{pp}_{pp}$ and $\Gamma^{pp}_{ph}$ remains on each device while the dense blocks are sharded like $T_2$. One could imagine that this becomes a limiting factor at some point and that both the $T_2$ amplitudes and the interaction need to be distributed. This will likely require another substantial upgrade.

\section{Conclusion}
\label{sec:conclusion}
In this work, we introduced an updated version of \nulattice{} to extend lattice many-body calculations to larger model spaces and modern accelerator architectures. This was enabled by switching from NumPy to \jax{}. The main improvements arise from data-oriented representations, vectorized and JIT-compiled tensor operations, a custom iterative eigensolver, and distributed-memory execution. These changes reduce interpreter overhead, avoid unnecessary dense diagonalizations, and improve both memory efficiency and parallel scalability.

The resulting implementation substantially increases the range of lattice sizes that can be treated efficiently with Hartree-Fock and coupled-cluster theory in the CCSD approximation. In particular, replacing repeated full diagonalizations with an iterative occupied-space eigensolver reduces the cost of the Hartree-Fock procedure, while distributed tensor contractions alleviate the memory and computational bottlenecks that dominate CCSD for large basis sizes at the cost of added communication. The overall redesign therefore shifts the practical limitations of \nulattice{} from software overhead toward the intrinsic computational cost of the underlying many-body methods.
These developments provide a scalable computational foundation for future lattice calculations with larger model spaces, more complex Hamiltonians, and higher-order many-body methods, while retaining the flexibility of a high-level Python implementation.

\section*{Data availability}

A complete reproduction package to generate the data and figures in this work based on \nulattice{} v2~\cite{booshan_2026_25224609_release} is available at Ref.~\cite{booshan_2026_25221416_repr}.

\section*{Acknowledgments}
This work was supported by the U.S.\ Department of Energy, Office of
Science, Office of Nuclear Physics, under Award No.~DE-FG02-96ER40963; by the U.S.\ Department of Energy, Office of Science, Office of Advanced Scientific Computing Research and Office of Nuclear Physics, Scientific Discovery through Advanced Computing (SciDAC) program (SciDAC-5 NUCLEI); by the Laboratory Directed Research and Development Program of Oak Ridge National Laboratory (ORNL); and by the RIKEN TRIP initiative (RIKEN Quantum). 
This research used resources of the Oak Ridge Leadership Computing Facility at the Oak Ridge National Laboratory, which is supported by the Advanced Scientific Computing Research programs in the Office of Science of the U.S.\ Department of Energy under Contract No.~DE-AC05-00OR22725.
This research used resources of the National Energy Research Scientific Computing Center (NERSC), a Department of Energy User Facility using NERSC award NP-ERCAP0039149.

\bibliographystyle{apsrev4-1-mh-mod}
\bibliography{refs}

\onecolumn \appendix \setcounter{table}{0} \section{Hardware specifications} \label{sec:appendix:hardware_specs}
\begin{table}[H]
    \centering
    \caption{ Configurations used for benchmarking.
    Unless explicitly stated, only one GPU is used. 
    }
    \renewcommand{\arraystretch}{1.2}
    \begin{tabular}{lccccc}
    \hline\noalign{\smallskip}
    Config name & CPU & RAM & GPU & GPUs per node & GPU platform \\ \noalign{\smallskip}\hline\noalign{\smallskip}
    Frontier & AMD EPYC 7A53 & 512~GB DDR4 & AMD MI250X & 4 (8 GCDs) & ROCm 7.1.1 \\
    Perlmutter GPU & AMD EPYC 7763 & 256~GB DDR4 & NVIDIA A100 & 4 & CUDA 12 \\
    Perlmutter CPU & 2$\times$ AMD EPYC 7763 & 512~GB DDR4 & -- & -- & -- \\
    \noalign{\smallskip}\hline
    \end{tabular}
    \label{tab:hardware_specs:configuration:node}
\end{table}

\begin{table}[H]
\centering
\caption{GPU hardware comparison of AMD Instinct MI250X (Frontier) and NVIDIA A100 SXM4 (Perlmutter).}
\label{tab:hardware_specs:configuration:gpu}
\renewcommand{\arraystretch}{1.2}
\begin{threeparttable}
\begin{tabular}{lcc}
\hline\noalign{\smallskip}
Specification &
AMD MI250X &
NVIDIA A100 SXM4 \\
\noalign{\smallskip}\hline\noalign{\smallskip}
Architecture
    & CDNA 2
    & Ampere \\

Process technology
    & TSMC 6~nm
    & TSMC 7~nm \\

Form factor
    & OAM
    & SXM4 \\

GPU memory
    & 64~GB HBM2e
    & 40~GB HBM2 / 80~GB HBM2e \\

Memory bandwidth
    & 3.2~TB/s
    & 1.55 / 2.0~TB/s \\

FP64
    & 47.9~TFLOPS
    & 9.7~TFLOPS \\

FP64 tensor / matrix
    & 95.7~TFLOPS
    & 19.5~TFLOPS \\

FP32
    & 47.9~TFLOPS
    & 19.5~TFLOPS \\

FP16 tensor / matrix
    & 383~TFLOPS
    & 312~TFLOPS \\

BF16 tensor / matrix
    & 383~TFLOPS
    & 312~TFLOPS \\

INT8
    & 383~TOPS
    & 624~TOPS \\

Compute units / SMs
    & 220~CUs
    & 108~SMs \\

Host interface
    & Infinity Fabric, 36+36~GB/s per GCD
    & PCIe 4.0 x16 \\

GPU interconnect
    & Infinity Fabric, 50--200~GB/s
    & NVLink, 600~GB/s \\

TDP
    & 500--560~W
    & 400~W \\

\noalign{\smallskip}\hline
\end{tabular}
\begin{tablenotes}[flushleft]
\footnotesize
\item MI250X values are per package (2 GCDs), except GPU memory, which is per GCD.
\item Values formatted as $A$ / $B$ refer to the 40~GB and 80~GB variants.
\end{tablenotes}
\end{threeparttable}
\end{table}

\begin{table}[H]
\centering
\caption{CPU hardware comparison of the AMD EPYC 7A53 (Frontier) and AMD EPYC 7763 (Perlmutter).}
\renewcommand{\arraystretch}{1.2}
\label{tab:hardware_specs:configuration:cpu}
\begin{threeparttable}
\begin{tabular}{lcc}
\hline\noalign{\smallskip}
Specification &
AMD EPYC 7A53 &
AMD EPYC 7763 \\
\noalign{\smallskip}\hline\noalign{\smallskip}
Architecture
    & Trento (Zen 3)
    & Milan (Zen 3) \\

Process technology
    & TSMC 7~nm
    & TSMC 7~nm \\

Cores
    & 64
    & 64 \\

Threads
    & 128
    & 128 \\

Base frequency
    & 2.00~GHz
    & 2.45~GHz \\

Max boost / turbo
    & --
    & 3.50~GHz \\

L3 cache
    & 256~MB
    & 256~MB \\

Memory type
    & DDR4
    & DDR4 \\

Memory channels
    & 8
    & 8 \\

Memory max speed
    & 3200~MT/s
    & 3200~MT/s \\

Memory theoretical bandwidth
    & 204.8~GB/s
    & 204.8~GB/s \\

Memory max capacity
    & --
    & 4~TB \\

PCIe generation
    & --
    & PCIe 4.0 \\

PCIe lanes
    & --
    & 128 \\

Socket
    & --
    & SP3 \\

Socket scalability
    & --
    & 1P / 2P \\

TDP
    & --
    & 280~W \\

Instruction extensions
    & AVX2
    & AVX2 \\

\noalign{\smallskip}\hline
\end{tabular}
\begin{tablenotes}[flushleft]
\footnotesize
\item Entries marked with ``--'' are not published by AMD; the EPYC 7A53 is a custom part for Frontier with no public specification sheet. Its base frequency is taken from the TOP500 list, and for its memory channels, speed, and bandwidth, we list the values of the EPYC 7003 series. Its I/O die connects to the GPUs over Infinity Fabric (36+36~GB/s per GCD) instead of PCIe, and its L3 size follows from eight Zen 3 core dies with 32~MB each. Each Frontier node has one EPYC 7A53 with 512~GB of DDR4.
\end{tablenotes}
\end{threeparttable}
\end{table}

\section{Wrangling the \jax{} environment} \label{sec:appendix:wrangling_jax}
\jax{} is still under active development and experiences significant breaking changes between versions. \nulattice{} is pinned to \jax{} v0.7.1, and all sharded calculations use \jax{}'s default partitioner, Shardy. On Frontier, we use the ROCm~7 plugin (\texttt{jax-rocm7-plugin} and \texttt{jax-rocm7-pjrt} 0.7.1) with the \texttt{rocm/7.1.1} module. There are still issues that may occur that can be resolved through environment flags. Some of the most common issues are listed here, but an excellent guide detailing all the XLA flags is available~\cite{xla_options_guide}.

\subsection{Numerical precision}
    By default, \jax{} uses 32-bit precision. Enabling 64-bit precision requires one of the following: 
    \begin{enumerate}
        \item \textbf{Shell environment}:
        \begin{verbatim}
            export JAX_ENABLE_X64=True  # or 1\end{verbatim}
        
        \item \textbf{Python entrypoint}:
        \begin{verbatim}
            import jax
            jax.config.update("jax_enable_x64", True)\end{verbatim}
        
        \item \textbf{Direct \texttt{os.environ} modification} (must be executed before importing \jax{}):
        \begin{verbatim}
            import os
            os.environ["JAX_ENABLE_X64"] = "True"\end{verbatim}
    \end{enumerate}

    \nulattice{} enforces 64-bit precision in its root \texttt{\_\_init\_\_.py} file using the Python entrypoint to ensure double precision is enabled before any computation is run. 
    
    \begin{quote}
    \small\textbf{Warning:} Invoking \texttt{jax.config.update("jax\_enable\_x64", True/False)} after \jax{} has executed any computation or module compilation affects only arrays created and functions traced afterward and can yield inconsistent types across distinct compilation units.
    \end{quote}
    
\subsection{Compilation cache}
By default, \jax{} does not persist JIT-compiled executables to disk across runs, incurring compilation overhead on every script execution. Enabling the persistent compilation cache requires specifying a cache directory via one of the following methods prior to the first JIT execution:

    \begin{enumerate}
        \item \textbf{Shell environment}:
        \begin{verbatim}
            export JAX_COMPILATION_CACHE_DIR="/path/to/cache"\end{verbatim}

        \item \textbf{Python entrypoint via \texttt{jax.config}}:
        \begin{verbatim}
            import jax
            jax.config.update("jax_compilation_cache_dir", "/path/to/cache")\end{verbatim}

        \item \textbf{Direct \texttt{os.environ} modification} (must be executed before importing \jax{}):
        \begin{verbatim}
            import os
            os.environ["JAX_COMPILATION_CACHE_DIR"] = "/path/to/cache"\end{verbatim}
    \end{enumerate}

    \begin{quote}
    \small\textbf{Warning:} The cache directory must be set before any JIT compilation occurs. Once compilation has commenced, setting or modifying the cache directory within the active process has no effect. Additionally, cache directories are treated as trusted; do not share a cache location with untrusted users.
    \end{quote}

    \noindent Further configuration options, such as setting minimum entry size thresholds (\texttt{jax\_persistent\_cache\_min\_entry\_size\_bytes}), configuring lower-level XLA backend caches (\texttt{jax\_persistent\_cache\_enable\_xla\_caches}), or streaming caches to cloud object storage and distributed filesystems, are documented in the official \jax{} persistent compilation cache API reference~\cite{jax0p7p1github}.
    
\subsection{Device memory and client allocator}
    On initialization, \jax{} preallocates $75\,\%$ of total device VRAM using an internal Best-Fit with Coalescing (BFC) allocator. Control this allocation behavior with the following client environment flags:
    
    \begin{itemize}
        \item \textbf{Disable greedy preallocation:}
    \begin{verbatim}
    export XLA_PYTHON_CLIENT_PREALLOCATE=false\end{verbatim}
        Forces \jax{} to allocate VRAM on demand as tensors materialize, enabling concurrent processes to share the GPU. Note that continuous dynamic allocation increases runtime overhead and risks memory fragmentation. 
    
        \item \textbf{Cap allocation ceiling:}
    \begin{verbatim}
    export XLA_PYTHON_CLIENT_MEM_FRACTION=0.90\end{verbatim}
        Restricts the BFC pool to a fixed fraction of physical VRAM (here, $90\,\%$). Use this to reserve explicit headroom for collective communication buffers, runtime scratchpads, or co-resident processes. All our GPU calculations use this setting, which gives 61.8~GB per MI250X GCD instead of the default 51.5~GB.
    
        \item \textbf{Route directly to platform allocators:}
    \begin{verbatim}
    export XLA_PYTHON_CLIENT_ALLOCATOR=platform\end{verbatim}
        Allocates and frees memory exactly on demand. This is the only setting that returns memory to the device, but it is slow and mainly useful for debugging out-of-memory errors.
    \end{itemize}
    
\subsection{Autotuning, GEMM, and async communications}
    When deploying \nulattice{} on AMD Instinct accelerators via ROCm, XLA's internal GEMM and convolution autotuning engine can trigger severe compilation hangs or fatal runtime panics (e.g., \texttt{hipErrorInvalidImage} or \texttt{stream\_executor::RedzoneAllocator} crash). 
    To bypass these failures and ensure deterministic compilation, autotuning must be disabled:
    \begin{verbatim}
        export XLA_FLAGS="${XLA_FLAGS} --xla_gpu_autotune_level=0"\end{verbatim}
    Disabling the autotuner instructs XLA to select standard, verified default GEMM algorithms from \texttt{rocBLAS} without running dynamic profiling passes during compilation.
    If targeting older AMD GPUs (such as GFX906/Radeon VII), it is additionally prudent to disable experimental Triton GEMM code paths:
    \begin{verbatim}
        export XLA_FLAGS="${XLA_FLAGS} --xla_gpu_enable_triton_gemm=false"\end{verbatim}
    Asynchronous collective communications can deadlock on ROCm. With ROCm~7.1.1 and \jax{} v0.7.1 on Frontier, sharded CCSD on a two-dimensional device mesh deadlocks unless asynchronous all-reduce operations are disabled. On a single-node $2\times4$ mesh with one process per GCD, asynchronous collective permutes must also be disabled. All our Frontier calculations therefore use
    \begin{verbatim}
        export XLA_FLAGS="${XLA_FLAGS} \
            --xla_gpu_disable_async_collectives=allreduce,collectivepermute"\end{verbatim}
    In our tests, this changes the CCSD time per iteration by at most 6\,\%.
    
\subsection{Compiler diagnostics}
    When debugging shape mismatches, memory overhead, or unexpected compilation latency, use XLA and \jax{} introspection flags:
    
    \begin{itemize}
        \item \textbf{Inspect HLO IR and optimization passes:}
        Dumps optimized and unoptimized High-Level Optimizer (HLO) computation graphs to disk as text and HTML files:
    \begin{verbatim}
        export XLA_FLAGS="--xla_dump_to=/tmp/xla_dumps \
                          --xla_dump_hlo_as_text \
                          --xla_dump_hlo_as_html"\end{verbatim}
        \item \textbf{Traceback filtering:}
    \begin{verbatim}
        export JAX_TRACEBACK_FILTERING=off\end{verbatim}
    \end{itemize}
    
    Due to the sheer verbosity of the HLO dumps, it is often beneficial to parse them with a large language model.

\section{Minimal distributed example} \label{sec:appendix:minimal_example}
The distributed implementation requires three steps: allocation of multiple accelerators through the batch scheduler, initialization of the \jax{} distributed runtime, and construction of a virtual device mesh.

\subsection{Frontier batch script}

A minimal Frontier submission script for a two-node, 16-GPU calculation with one process per GPU is

\begin{lstlisting}[language=bash]
#!/bin/bash
#SBATCH -A <project_id>
#SBATCH -J nulattice_ccsd
#SBATCH -p batch
#SBATCH -t 01:00:00
#SBATCH --nodes=2

# frontier/amd specific
module load rocm/7.1.1
module load rccl-net-plugin
export XLA_FLAGS="--xla_gpu_autotune_level=0 --xla_gpu_disable_async_collectives=allreduce,collectivepermute"
export XLA_PYTHON_CLIENT_MEM_FRACTION=0.90

# activate venv and run script: one process per GPU (8 per node)
source /path/to/.venv/bin/activate
srun -N2 --ntasks-per-node=8 -c7 --gpu-bind=none python Example_CCSD2.py --shard
\end{lstlisting}

The additional XLA options used for profiling or compiler inspection are not required for normal execution. See~\ref{sec:appendix:wrangling_jax} for more options. 

\subsection{Minimal \jax{} sharding example}

The essential \jax{} operations can be demonstrated without any \nulattice{} code. The distributed runtime is initialized before querying the available devices. The script must be launched with \texttt{srun}, e.g., from the batch script above; started with plain \texttt{python}, \texttt{jax.distributed.initialize()} finds no cluster environment and raises a \texttt{ValueError}. The global device set is then reshaped into a square logical mesh and the two leading dimensions of a four-dimensional tensor are distributed over its two mesh axes.

\begin{lstlisting}[language=Python]
import math
import numpy as np

import jax
import jax.numpy as jnp
from jax.sharding import Mesh, NamedSharding
from jax.sharding import PartitionSpec as P

# MUST ALWAYS COME BEFORE ANY OTHER JAX CALL
jax.distributed.initialize()
jax.config.update("jax_enable_x64", True)

n_devices = jax.device_count()
q = math.isqrt(n_devices)

assert q * q == n_devices, (
    "Total device count must be a perfect square"
)

devices = np.asarray(jax.devices()).reshape(q, q)
# axis name can be any string
mesh = Mesh(devices, axis_names=("nodes", "gpus"))

p = 4 * q
h = 4

x = jnp.arange(
        p * p * h * h, 
        dtype=jnp.float64
    ).reshape(p, p, h, h)

pphh_sharding = NamedSharding(
    mesh, 
    P("nodes", "gpus", None, None)
)

x = jax.device_put(x, pphh_sharding)
\end{lstlisting}

\subsection{Minimal \nulattice{} CCSD example}

The same initialization is incorporated into a \nulattice{} calculation through the \texttt{ShardingManager}. A minimal CCSD driver is shown below.

\begin{lstlisting}[language=Python]
import argparse
import math

import jax

from NuLattice.utils._jax_types import ShardingManager

def main():
    parser = argparse.ArgumentParser()
    parser.add_argument("--L", type=int, default=9)
    parser.add_argument("--shard", action="store_true")
    args = parser.parse_args()

    sm = None

    if args.shard:
        # Initialize before querying global devices.
        jax.distributed.initialize()

        n_devices = jax.device_count()
        q = math.isqrt(n_devices)

        assert q * q == n_devices, (
            "Total device count must be a perfect square"
        )

        # q x q virtual topology, independent of
        # the physical nodes x GPUs/node layout.
        sm = ShardingManager(q, q)

        if jax.process_index() == 0:
            print("Processes:", jax.process_count())
            print("Global devices:", n_devices)
            print("Local devices:", jax.local_device_count())
            print(f"Logical mesh: {q} x {q}")

    # Imports that may initialize JAX can safely occur
    # after distributed initialization.
    import NuLattice.lattice as lat
    import NuLattice.references as ref
    import NuLattice.CCM.coupled_cluster as ccm
    from NuLattice.utils._jax_types import (
        OneBodyOperator, TwoBodyOperator, ThreeBodyOperator)

    a_lat = 2.0
    vT1 = -8.0
    vS1 = -8.0
    cE = 5.5

    lattice = lat.get_lattice(args.L)
    nstat = 4 * args.L**3

    Tkin = OneBodyOperator.from_list(
        lat.Tkin(lattice, args.L), nstat)
    V2 = TwoBodyOperator.from_list(
        lat.contacts(vT1, vS1, lattice, args.L), nstat)
    V3 = ThreeBodyOperator.from_list(
        lat.NNNcontact(cE, lattice, args.L), nstat)

    ref_state = ref.ref_16O_gs

    refEn, fock_mats, two_body_int = (
        ccm.get_norm_ordered_ham(
            args.L,
            ref_state,
            Tkin,
            V2,
            V3,
            NO2B=True,
        )
    )

    corrEn, t1, t2 = ccm.ccsd_solver(
        fock_mats,
        two_body_int,
        eps=1.e-8,
        maxSteps=100,
        max_diis=4,
        mixing=0.5,
        delta=0.0,
        verbose=True,
        ccs=False,
        sm=sm,
    )

    phys_unit = lat.phys_unit(a_lat)
    energy = (refEn + corrEn) * phys_unit

    if jax.process_index() == 0:
        print(f"Ground-state energy: "
              f"{energy:.6f} MeV")

if __name__ == "__main__":
    main()
\end{lstlisting}

Only the construction of \texttt{ShardingManager} distinguishes the distributed CCSD call from its single-device counterpart. The physical allocation is first exposed to \jax{} as a global device set, after which the driver constructs the square virtual topology required by the tensor decomposition of \nulattice{}. Thus, a physical $2 \times 8$ Frontier allocation is treated internally as a $4 \times 4$ virtual mesh and only requires a few lines to set up. 

The requirement that the number of devices be a perfect square arises from the distributed tensor-transposition strategy discussed in Sec.~\ref{sec:ccsd:scaling:topology}. In addition, the numbers of particle and hole states must both be divisible by the logical mesh dimension $q$ unless padding is introduced.

\end{document}